\documentclass{format/aa}

\usepackage[T1]{fontenc}
\usepackage{txfonts}
\usepackage{graphicx}
\usepackage{amsmath}
\usepackage{multirow}
\usepackage{url}

\usepackage{hyperref}
\hypersetup{
  colorlinks   = true,
  urlcolor     =[RGB]{255, 104, 68},
  linkcolor    =[RGB]{255, 104, 68},
  filecolor    =[RGB]{255, 104, 68},
  citecolor    =[RGB]{255, 104, 68}
}

\IfFileExists{orcidlink.sty}{\usepackage{orcidlink}}{%
  \usepackage{tikz}%
  \definecolor{orcidgreen}{HTML}{A6CE39}%
  \DeclareRobustCommand{\orcidlink}[1]{\href{https://orcid.org/##1}{%
    \begin{tikzpicture}[baseline=-0.4ex]
      \fill[orcidgreen] (0,0) circle (0.85ex);
      \node[white, font=\sffamily\bfseries\fontsize{4.5}{4.5}\selectfont, inner sep=0] at (0,0) {iD};
    \end{tikzpicture}}}}

\begin{document}

\title{A wideband pulse-broadening--dispersion-measure relation for 39 southern pulsars from 704 to 4032\,MHz}
\titlerunning{A wideband $\tau$--DM relation for 39 southern pulsars}

\author{
      D.~Vohl\inst{1}\fnmsep\thanks{E-mail: vohl@astron.nl}\orcidlink{0000-0003-1779-4532} \and
      L.~Oswald\inst{2,3,4}\orcidlink{0000-0002-0838-0680} \and
      M.~Keith\inst{5}\orcidlink{0000-0001-5567-5492} \and
      J.~Green\inst{6}\orcidlink{0000-0002-2670-188X} \and
      F.~Jankowski\inst{7}\orcidlink{0000-0002-6658-2811} \and
      G.~Shaifullah\inst{8,9,10}\orcidlink{0000-0002-8452-4834} \and
      R.~Bhat\inst{11}\orcidlink{0000-0002-8383-5059} \and
      A.~Szary\inst{12}\orcidlink{0000-0002-9667-8937}
}
\institute{
    ASTRON, Netherlands Institute for Radio Astronomy, Oude Hoogeveensedijk 4, 7991 PD Dwingeloo, The Netherlands
\and
    Astrophysics Group, Cavendish Laboratory, University of Cambridge, J. J. Thomson Avenue, Cambridge CB3 0HE, UK
\and
    School of Physics \& Astronomy, University of Southampton, Southampton SO17 1BJ, UK
\and
    Department of Astrophysics, University of Oxford, Denys Wilkinson Building, Keble Road, Oxford OX1 3RH, UK
\and  
    Jodrell Bank Centre for Astrophysics, Department of Physics and Astronomy, The University of Manchester, Manchester M13 9PL, UK
\and
    LPC2E, OSUC, Univ Orleans, CNRS, CNES, Observatoire de Paris, F-45071 Orleans, France
\and
    Dipartimento di Fisica ``G. Occhialini'', Università degli Studi di Milano-Bicocca, Piazza della Scienza 3, I-20126 Milano, Italy 
\and
    INFN, Sezione di Milano-Bicocca, Piazza della Scienza 3, I-20126 Milano, Italy 
\and
    INAF – Osservatorio Astronomico di Cagliari, Via della Scienza 5, I-09047 Selargius (CA), Italy
\and
    SKA Observatory, Science Operations Centre, CSIRO ARRC, 26 Dick Perry Avenue, Kensington, WA 6151, Australia
\and
    International Centre for Radio Astronomy Research, Curtin University, Bentley, WA 6102, Australia
\and
    Janusz Gil Institute of Astronomy, University of Zielona G\'ora, Licealna 9, 65-417 Zielona G\'ora, Poland
      }
\authorrunning{D.~Vohl et al.}

\date{Received ---; accepted ---}

\abstract
{Relations between pulse broadening and dispersion measure (DM) are used to forecast interstellar scattering in planning pulsar surveys, in simulating pulsar populations and in interpreting the scattering of fast radio bursts.
Given these relations are usually fitted to measurements compiled from many telescopes and methods, the statistical scatter on the relation is large and it is currently unclear what fraction reflects line-of-sight variation, and what fraction reflects the heterogeneity of the input.
Over a limited band, a residual dispersion delay and a scattering tail are hard to tell apart when each subband is fitted separately.}
{We aim to measure the interstellar pulse-broadening time $\tau$ with one fit across 704 to 4032\,MHz of continuous bandwidth, leaving its frequency index free, and to set an empirical $\tau$--DM relation and measure its scatter.}
{For 39 pulsars of the Pulsar Radio Emission Statistics survey, observed with the Murriyang/Parkes Ultra-Wideband Low receiver, we jointly fit one intrinsic profile, a power law $\tau \propto \nu^{-\alpha}$ and a dispersion offset.}
{Fits with $\alpha \geq 3$ have a median $\alpha = 4.08$, consistent with the 4--4.4 expected index for turbulent scattering, for the exponential broadening function we assume, and agree with catalogued measurements for the 29 pulsars in common (median offset $+0.07$\,dex, rank correlation $0.97$).
The relation is $\log_{10}\tau[\mathrm{s}] = (-6.41 \pm 0.78) + (1.64 \pm 0.32)\log_{10}\mathrm{DM}$ for $42 < \mathrm{DM} < 1077$\,pc\,cm$^{-3}$, with an intrinsic scatter of $0.55$\,dex.
The slope depends on a cut at $\alpha \geq 3$ and on the survey's detection floor of $\tau \simeq 0.3$\,ms, and the scatter remains between $0.48$ and $0.69$\,dex for every evaluated fitting method.
We find the cut itself is well founded, with rejected fits sitting $0.82$\,dex above catalogued values, against $0.10$\,dex for those it keeps. 
The method is also robust to profile evolution masquerading as broadening, with all of 648 simulated profiles that evolve with frequency but are not scattered being rejected.
Among the 39 pulsars, ten have no previously catalogued scattering measurement.}
{The slope of a fitted $\tau$--DM relation depends on the sample and the analysis, whereas the scatter about the relation is stable across analysis choices.
To forecast scattering at a given DM, the relation is therefore best used as a distribution of $\tau$ rather than as a single median value.}


\maketitle

\section{Introduction}
\label{sec:intro}

Radio waves from pulsars are scattered by electron-density inhomogeneities of the interstellar medium (ISM) as they travel from source to our telescopes. 
Multipath propagation through inhomogeneities delays part of the radiation, convolving the initial pulse shape with a one-sided pulse-broadening function (PBF) whose characteristic time $\tau$ rises steeply towards low frequencies. 
For a thin screen of Kolmogorov turbulence the expectation is $\tau \propto \nu^{-\alpha}$, where $\nu$ is the observing frequency and the frequency index is $\alpha = 4.4$, reducing to $\alpha = 4$ for a Gaussian-correlated screen \citep{williamson1972,romani1986,rickett1990}. 

Scattering greatly impairs a range of scientific cases in time-domain astronomy. 
It limits the timing accuracy achievable for distant pulsars, which timing arrays avoid for this reason \citep{hemberger2008, tiburzi2026, shannon2026}, and it biases pulse-width, pulse-shape and polarisation measurements towards the bottom of any wide band \citep{li2003, karastergiou2009, oswald2026}.
It also biases detection, with a population of highly scattered fast radio bursts remaining undetected by current surveys \citep{caleb2026}.
Empirical $\tau$--dispersion-measure (DM, the column density of free electrons along the line of sight in pc\,cm$^{-3}$, which sets a dispersive delay $\propto \nu^{-2}$) relations are used to predict scattering for sources that have never been measured \citep{yao2017}.
For fast radio bursts, comparing the measured scattering with the Galactic relation helps split host-galaxy scattering from intergalactic scattering \citep{cordes2019}. The host's contribution to the DM, which enters the DM--redshift relation as a free term \citep{macquart2020}, can also be bounded from scattering calibrated on Galactic pulsars \citep{cordes2022}.

Empirical $\tau$--DM relations have commonly been fitted to heterogeneous compilations spanning many telescopes, epochs and analysis methods \citep{bhat2004,krishnakumar2015}. 
The statistical scatter on the relation is large\footnote{\citet{bhat2004} describe the scatter of $\tau$ about their trend as roughly two to three orders of magnitude.} and it is currently unclear what fraction reflects line-of-sight variation, and which fraction reflects the heterogeneity of the input.
Wideband homogeneous analyses are now becoming available \citep{lohmer2004,geyer2017,krishnakumar2019,jankowski2026} to tackle these issues. 

Measurements from a single instrument with a wide fractional bandwidth provide a step change opportunity. 
The Ultra-Wideband Low (UWL) receiver on Murriyang, CSIRO's 64-m Parkes Radio Telescope, covers 704 to 4032\,MHz continuously in a single observation \citep{hobbs2020}, a factor of $5.7$ in frequency, over which $\tau$ varies by more than two orders of magnitude for $\alpha \simeq 4$.
UWL data remove the need to combine epochs or instruments, allowing to fit $\alpha$ directly.
 
Over a limited band, DM uncertainty and scattering tail are nearly degenerate when fitted independently. 
However, the fact that dispersion delays all parts of the profile equally, whereas scattering convolves it with a one-sided kernel, fitting the full profile reduces the degeneracy, as joint wideband models of profile and dispersion do in pulsar timing \citep{pennucci2014,pennucci2019,lentati2017}. 

The wideband analyses above are dominated by data below 200\,MHz, where scattering dominates the profile, and \citet{jankowski2026} combine four instruments and derive scattering indices both from profile fits in each subband and from a model of how pulse width scales with frequency.
Here we instead fit all subbands jointly, with one intrinsic profile, a single power law in $\tau$ with free $\alpha$, and a dispersion offset, to observations from a single instrument covering 704 to 4032\,MHz.

In this paper we measure $\tau$ for pulsars in the Pulsar Radio Emission Statistics Survey (PRESS) using a joint fit across the whole UWL band (Section~\ref{sec:method}), present the resulting $\tau$--DM relation and the single vetting criterion it depends on (Section~\ref{sec:results}), and discuss what the scatter means and why the jointly fitted dispersion offset should not be read as a DM measurement (Section~\ref{sec:discussion}).

\section{Observations}
\label{sec:obs}

\subsection{The survey}
\label{subsec:the-survey}
PRESS observes a sample of southern pulsars with the Parkes UWL receiver, which covers 704 to 4032\,MHz in a single band \citep{hobbs2020}.
The observations used here were obtained between 1 April 2020 and 22 October 2021 and include 504 epochs on 185 pulsars, with 267 epochs taken in 2020, and 237 in 2021 (for details, refer to Table~\ref{tab:epochs}).
The cadence is uneven as the survey was designed to study polarimetric properties of pulsars with wideband spectra, not for pulsar timing.
The median pulsar in the set contributes 2 epochs and the mean 2.7; 86 pulsars were observed once, 25 five times or more, and 12 ten times or more, with a maximum of 25 for J2053$-$7200.

The band is divided into 26 polyphase filter bank sub-bands of 128\,MHz centred from 768 to 3968\,MHz, each channelised at 1\,MHz, giving 3328 channels across the receiver.
The Medusa backend coherently dedisperses each 1-MHz channel before folding \citep{hobbs2020}, removing the dispersive delay within a channel but not between channels.
The smearing that remains within a channel therefore scales with the error in the DM used, not with the DM itself.
For the largest fitted dispersion offset among the vetted fits it is $0.12$\,ms in the lowest subband used, at most $2.5$ per cent of the fitted $\tau$ there.
The data are folded at the pulsar's ephemeris in full polarisation, divided into 1024 phase bins\footnote{With the exception of J1939+2134 (B1937+21) which is divided into 256 phase bins.} and written to disc as PSRCHIVE archives \citep{vanstraten2012}, one per sub-band and epoch.
A pulsed signal injected into the feed is recorded a few minutes either side of nearly every science pointing in order to determine the relative gains and phases between the two polarisation receptors of the receiver, and every pulsar in the sample has such a scan.
The survey verifies the dispersion measure and the ephemeris with \texttt{pdmp}, and the rotation measure with \texttt{rmfit}, before the archives are released for analysis.

\subsection{Data reduction}
\label{subsec:data-reduction}
We summarise the data reduction and calibration below.
We solve the differential gain and phase between the two receptors from the injected pulsed signal with the \textsc{SingleAxis} model of PSRCHIVE's \texttt{pac}, and apply the solution to each archive before averaging.
This is not a full cross-coupling solution, so a residual instrumental term remains, which leaks polarised flux into total intensity at the per cent level and in a frequency-dependent way \citep{vanstraten2013}; its effect on $\tau$, measured from total intensity, is correspondingly small.
No absolute flux scale is applied for the same reason.
Archives are recorded in the coherency basis, so total intensity is formed as $I = AA + BB$, the sum of the power detected in the two receptors, A and B.

Each subband is de-dispersed with PSRCHIVE before any cleaning, so the cleaning acts on aligned pulses rather than on the dispersion sweep.
Radio frequency interference is removed in four passes.
A discrete wavelet transform (Daubechies-4, three levels) is applied along the frequency axis at each phase bin, where we null all coefficients exceeding 3.5 times the median absolute deviation (MAD). 
The threshold is being pooled across all integrations and phase bins for each Stokes parameter and each level.
This exploits the fact that interference is narrowband where the pulsar's spectrum is smooth, i.e., for every pulsar in the fitted sample the scintillation decorrelation bandwidth implied by the fitted $\tau$, $\Delta\nu \simeq 1/2\pi\tau$, is below 1\,MHz. 
Hence, no real spectral structure survives the channelisation to be clipped.

We reject residual outliers using an isolation forest. 
A table of interference bands known to the UWL is used to mask impacted channels\footnote{\url{https://www.atnf.csiro.au/observers/memos/Parkes_UWL_proposal.pdf}, Table 1, last accessed October 2026.}. 
Finally the per-integration, per-channel off-pulse root-mean-square is computed from Stokes~$I$ and channels greater than $4\times$MAD above the median are discarded. A per-channel off-pulse median is then subtracted to flatten the bandpass.
Between a quarter and a fifth of channels are typically lost in the lower half of the band, where the interference environment is worst, and few at higher frequencies.

The cleaned subbands are recombined into a full-band dynamic spectrum, and the delays between subbands are removed.
Epochs are then aligned to a common phase reference before averaging, using a bright reference subband and requiring a per-epoch signal-to-noise ratio (SNR) of at least 8\footnote{The SNR is relaxed to 4.8 for five pulsars too faint to align at the default floor.}.
474 of the 504 epochs (94\%) meet the SNR requirement. 
Epochs are combined with inverse-variance weighting. 
Finally, averaged data are binned to 16 frequency subbands for the fits presented here.

\section{Method}
\label{sec:method}

\subsection{The model}
\label{subsec:the-model}

For subband $b$ with centre frequency $\nu_b$ we model the observed profile, as a function of pulse phase $\phi$, as
\begin{equation}
  m_b(\phi) = a_b \left[ x \otimes \mathrm{PBF}(\tau_b) \right]
              (\phi - \Delta\phi_b) + c_b ,
  \label{eq:model}
\end{equation}
where $\otimes$ denotes convolution, $x$ is a single intrinsic profile shared by every subband, $a_b$ and $c_b$ are a per-subband scale and baseline, and the two propagation terms are 
\begin{equation}
  \tau_b = \tau_{\rm ref}\left(\nu_b/\nu_{\rm ref}\right)^{-\alpha},
  \qquad
  \Delta\phi_b = \frac{K\,\Delta\mathrm{DM}}{P}
                 \left(\frac{1}{\nu_b^{2}} - \frac{1}{\nu_{\rm ref}^{2}}\right),
\end{equation}
with $\Delta\mathrm{DM}$ the dispersion offset between true DM and DM used to dedisperse the data, $P$ the pulse period and $K = 4.148808 \times 10^{3}$\,MHz$^{2}$\,pc$^{-1}$\,cm$^{3}$\,s, the physical value of the dispersion constant.

\begin{figure*}
\centering
\includegraphics[width=\textwidth]{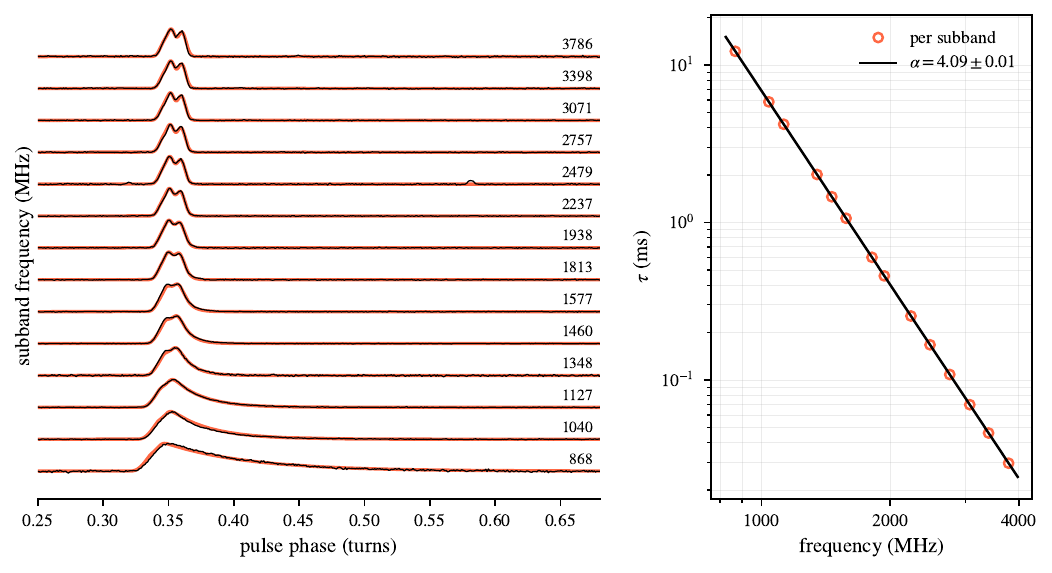}
\caption{
      A joint fit, for J1600$-$5044. 
      \emph{Left:} observed subband profiles (black) with the fitted model (orange), offset vertically and labelled in MHz, with the lowest frequency at the bottom.
      The profiles have been rotated in phase so that the pulse and its tail are contiguous rather than wrapping at the period boundary. 
      The tail lengthens monotonically towards low frequency while one intrinsic profile is shared by every subband. \emph{Right:} the implied $\tau$ per subband and the fitted power law: $\tau = 6.9$\,ms at 1\,GHz with $\alpha = 4.09 \pm 0.01$ over 14 usable subbands.
}
\label{fig:example}
\end{figure*}

The PBF corresponds to the thin-screen one-sided exponential \citep{williamson1972},
\begin{equation}
  \mathrm{PBF}(t;\tau) =
  \begin{cases}
    \dfrac{1}{\tau}\exp\left(-\dfrac{t}{\tau}\right) & \mathrm{for}\ t \geq 0, \\[10pt]
    0 & \mathrm{for}\ t < 0,
  \end{cases}
  \label{eq:pbf}
\end{equation}
which we evaluate by wrapping the kernel over the pulse period, $\sum_{m \geq 0} \mathrm{PBF}(t + mP;\tau)$ for $0 \leq t < P$, instead of truncating at the window edge.
Here $t$ is the delay after the time at which the unscattered pulse would have arrived, $\tau$ is the $1/e$ pulse-broadening time, equal to the mean delay, $m$ counts rotations, and $\mathrm{PBF}(\tau_b)$ in Equation~\ref{eq:model} is Equation~\ref{eq:pbf} with $\tau = \tau_b$.
The wrapping is important in cases where $\tau$ becomes a significant fraction of $P$, which it does for the most scattered pulsars in our sample, i.e. $\tau/P = 0.06$ in the lowest subband for J1600$-$5044 shown in Figure~\ref{fig:example} and considerably more at the bottom of the band for the highest-DM objects. 
A truncated kernel would place flux outside the period and bias $\tau$ at low frequencies.

The reference frequency $\nu_{\rm ref}$ is not fixed for all pulsars.
Instead, each fit pivots on the geometric mean of the used subbands, $\simeq 1.7$\,GHz, keeping the pivot within the band.
It does not decorrelate $\tau_{\rm ref}$ from $\alpha$: at the pivot the two fitted parameters are anticorrelated, with a median correlation coefficient of $-0.89$ ($-0.99$ to $-0.66$), and they become uncorrelated near a median of 990\,MHz, where the long low-frequency tails constrain $\tau$ best.
To ease comparison to other works, including the pulsar catalogue \citep{manchester2005}, values of $\tau$ are reported at 1\,GHz. 
$\tau_{1\,GHz}$ is obtained from $\tau_{\rm ref}$ and $\alpha$ together. 
The quoted uncertainties at 1\,GHz include that covariance, which is why they are smaller than the uncertainty of $\alpha$ alone would suggest; 1\,GHz is close to where each $\tau$ is best determined.
For all but five of the fits retained by the vetting of Section~\ref{subsec:vetting}, 1\,GHz lies at or above the centre of the lowest subband used, inside the fitted band, so the reported $\tau$ is interpolated rather than extrapolated.
For those five it is extrapolated, by a median factor of 1.6 and at most 3.3. 
The quoted uncertainties are statistical, and unmodelled profile evolution can bias $\tau$ by up to about 0.1\,dex, or by up to 0.8\,dex when the evolution is as steep as scattering (Section~\ref{subsec:simulation}).
The free parameters are $\tau_{\rm ref}$, $\alpha$, $\Delta\mathrm{DM}$, the shape parameters of $x$, and $(a_b, c_b)$ per subband. 
All subbands are fitted simultaneously.

Sharing one intrinsic profile across the band is an approximation: real profiles evolve with frequency. 
We return to this in Section~\ref{subsec:ddm}.

\subsection{Vetting}
\label{subsec:vetting}

We apply five vetting criteria in the following order.

\emph{Significance.} Subbands whose profile SNR falls below 5 are discarded. 
A fit is only retained if $\tau_{\rm ref}$ exceeds its own uncertainty by a factor of 3 and if including scattering improves the scaled $\chi^{2}$ by at least 25.
Together with the resolution and extrapolation criteria below, this leaves 91 fits with a median $\tau$ significance of 24.

\emph{Interference surviving mitigation.} A SNR floor cannot reject RFI because RFI is bright. 
We therefore flag subbands that are bright and poorly correlated with the band-average template, the correlation being maximised over all circular phase shifts so that genuine propagation delays are not affecting results. 
Six of 185 pulsars have at least one such subband.
Only one of the six is retained in the fitted sample, and refitting it without the contaminated subband moves $\tau$ by 0.3\%. 

\emph{Resolution.} We require $\tau$ to exceed two phase bins at the bottom of the band, and that it does not exceed 30\% of a rotation there, beyond which the tail wraps and $\tau$ is not measurable. 
Below two bins, there is no resolved decay to fit, and residual dispersion or intrinsic asymmetry contributes sub-bin structure just as well.

\emph{Extrapolation.} $\tau$ is quoted at 1\,GHz but measured wherever the subbands were usable, and a heavily scattered pulsar loses the bottom of the band entirely, where there is no detectable pulse left to fit. 
We therefore require that referring $\tau$ to 1\,GHz inflates it by no more than a factor of five. 
This is largely motivated by J1901+0435 for which 6 subbands survive, none below 2237\,MHz, with a clean and well-resolved fit within its own band ($\tau = 52$\,ms at 2237\,MHz, spanning 77 phase bins) whose value at 1\,GHz is $3.8$\,s (i.e. 5.5 rotations).
Its formal uncertainty does not include the $\alpha$ error, which dominates once $\tau$ is carried that far below the lowest frequency actually measured. 
The criterion removes one fit, and including it would change the relation by $0.01$ in slope.

Subband centre frequencies are inverse-variance weighted instead of taken as the midpoint of each bin's nominal edges. 
This distinction is negligible over most of the band but is consequential at the bottom of the band.
Below $\sim\!1088$\,MHz, channels survive interference excision while carrying $\sim\!10^{3}$ times the noise, so a uniformly weighted centre would misplace the lowest bin of a coarser, eight-band split by $\sim\!180$\,MHz.
At the sixteen-band resolution used here the effect is small --- the range in $\log\nu$ spanned by the fitted subbands changes by $1.5\%$ and the median $\alpha$ by $-0.10$ --- but it is present in every $\nu^{-\alpha}$ fit.
We therefore correct for it throughout.

\emph{The power-law index.} Finally we require $\alpha \geq 3$. 
This is the criterion the result depends on most heavily and we treat it explicitly in Section~\ref{subsec:alphacut}.

In summary, the complete configuration is as follows: 
\begin{itemize}
\item 16 subbands; 
\item an intrinsic profile of four von Mises components; 
\item a fitted dispersion offset; 
\item a per-subband SNR floor of 5; 
\item $\tau$ significance $\geq 3$; 
\item scaled $\Delta\chi^{2} \geq 25$; 
\item $\tau$ at the bottom of the band between 2 phase bins and 0.3 rotations;
\item extrapolation to 1\,GHz at most a factor 5; and 
\item $\alpha \geq 3$. 
\end{itemize}
Centres and relative amplitudes of von Mises components are shared across the band, with widths scaling as $(\nu/\nu_{\rm p})^{-\beta}$, where $\beta$ is a fitted index and $\nu_{\rm p}$ the pivot frequency of the fit.

We dynamically set subbands by splitting the usable frequency range of each pulsar into equal intervals in $\log \nu$.
This way, no bin falls outside the band in which a given pulsar was detected. 
The noise model follows a Normal distribution and is white in phase, where we evaluate the noise standard deviation $\sigma$ per-bin and per-subband from the off-pulse region at the subband pooling stage. 
The fit minimises the corresponding weighted sum of squares. 
Within each subband, the profile's amplitude and baseline are solved analytically at each step.
We optimise using the shared intrinsic profile, $\tau$, $\alpha$ and the dispersion offset. 
The solver is restarted from three values of $\tau$, and minimized on $\chi^2$ using bounded least squares.

Standard errors are taken from the Jacobian matrix evaluated from the best fit. 
Since the per-bin $\sigma$ describes the radiometer noise and not the mismatch between the multi-component intrinsic profile and the observed profile, we scale the covariance matrix by the reduced $\chi^{2}$ of the fit, as given by $\mathrm{cov} = (J^{T}J)^{-1}\,\chi^{2}/N_{\rm dof}$, where $J$ is the Jacobian of the model with respect to its parameters, $J^{T}$ its transpose, and $N_{\rm dof}$ the number of degrees of freedom.  
The raw reduced $\chi^{2}$ of the vetted fits has a median of 4.5 and lies between 3 and 20 for 32 of the 39, even for visually excellent fits, with the rescaling inflating the error bars to the fit and not simply to the noise.
The same factor is applied to the $\Delta\chi^{2}$ in the vetting process. 
The uncertainty on $\tau$ at 1\,GHz additionally propagates the uncertainty in $\alpha$ and its covariance with $\ln\tau$.

We do not impose an upper bound on $\alpha$, even if three fits exceed 5, which is above both the uniform-Kolmogorov value of 4.4 and the published indices of \citet{bhat2004} ($3.86 \pm 0.16$ globally), \citet{geyer2017} (1.50--4.0) and \citet{oswald2021} ($4.0 \pm 0.6$).
The only one of the three with a catalogued value, J1823$-$1115, lies $0.15$\,dex below it, the most negative offset among the 29 pulsars in common, and fits further from $\alpha = 4$ tend to disagree more with the catalogue.
Adding an upper bound cut on $\alpha$ would remove two of the new measurements while moving the slope by 0.01.
We therefore decide not to impose such a cut.

$\tau$ is measured primarily by the bottom of the band, where $\nu^{-\alpha}$ is at its broadest and where the subbands sit furthest from the pivot and hence weighs most heavily on $\alpha$; that is also where the SNR is often lowest --- so the most influential subband can also be the least reliable. 
We therefore refit every pulsar with its lowest subband removed. 
Five of the 39 vetted fits fall below the significance threshold when this is done; we do report them instead of rejecting them, since at this sample size the difference in catalogue agreement between the fragile and robust groups rests on a single pulsar. 
Two of the ten new measurements are affected in this way and are marked in Table~\ref{tab:new}.

We exclude one pulsar, namely J1605$-$5257.
Its fitted $\tau$ of 8.3\,ms at DM $= 35$\,pc\,cm$^{-3}$ lies $+1.8$\,dex above the relation, which is not due to scattering. 
Rather, its half-power width is not monotonic in frequency (67, 48 and 60\,ms at 904, 2232 and 3832\,MHz), and its trailing asymmetry is largest at the top of the band, where scattering is weaker by a factor $(3832/904)^{4} \approx 320$. 
The fit is absorbing an intrinsically asymmetric profile into a tail. 
It is excluded throughout.
Including it would flatten the slope of Equation~\ref{eq:relation} from $1.64$ to $1.26$, a change of $1.2\sigma$ ($0.18$, or $0.40\sigma$, with the capped weights of Table~\ref{tab:ladder}).

We run two extra checks that do not affect the fitted sample.
First, eight pulsars are rejected from the fitted sample upon a consistency check between the fitted dispersion offset and the observed drift of their profile across the band.
Second, seven pulsars from the wider sample have profiles consistent with noise (non-detections), which are therefore not included in the fitted sample.

\section{Results}
\label{sec:results}

\subsection{The power-law index}
\label{sec:alpha}

\begin{figure*}
\centering
\includegraphics[width=\textwidth]{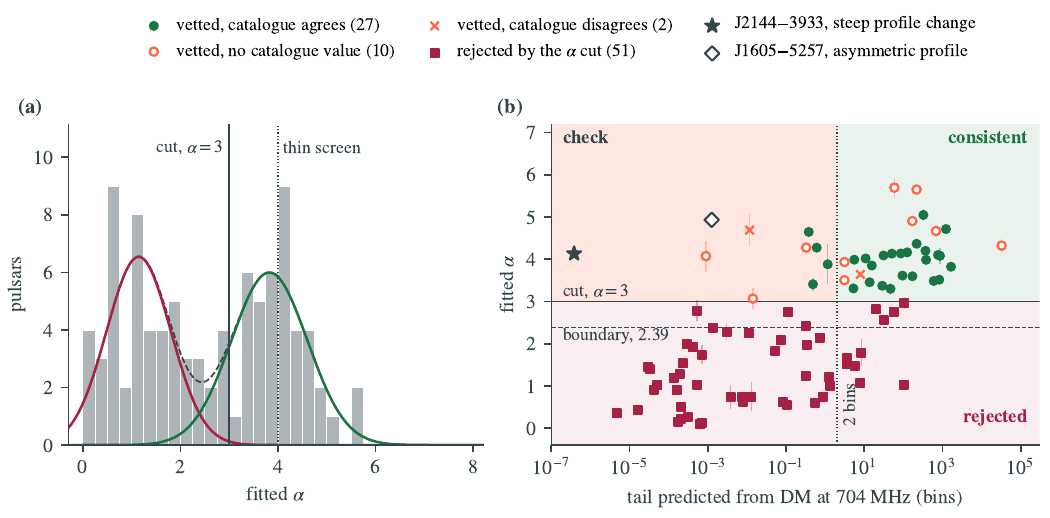}
\caption{
      Fitted $\alpha$ and the $\alpha$ cut.
      (a) Bimodal distribution of fitted $\alpha$ for the 91 significance-passing fits, with the two components of a Gaussian mixture (coloured) and their sum (dashed).
      (b) Fitted $\alpha$ for the 90 fits of Table~\ref{tab:alphacut} against the tail expected from DM alone at 704\,MHz (Equation~\ref{eq:bhat}), which predicts our $\tau$ only to within 1.16\,dex (rms).
      The solid line is the cut at $\alpha = 3$, the dashed line the boundary between the mixture components, and the dotted line the 2-bin resolution limit of our vetting.
      Fits in the green region pass the cut where DM predicts a resolvable tail, those in the orange region pass it although DM does not, and those in the red region are rejected.
      Green circles are vetted pulsars whose $\tau$ agrees with a catalogued value to within 0.5\,dex, open orange circles are vetted pulsars without a catalogued value, and orange crosses are those whose catalogued value differs from ours by more than 0.5\,dex.
      The star is J2144$-$3933, whose trailing component grows steeply towards low frequency and which fails only the resolution criterion, and the diamond is J1605$-$5257, excluded for its asymmetric intrinsic profile.
}
\label{fig:alpha}
\end{figure*}

Figure~\ref{fig:alpha} shows the distribution of the fitted $\alpha$ for the 91 significance-passing fits. 
Above the cut, the median is $\alpha = 4.08$ (4.07 over the 39 vetted fits). 
The fact that the median lands in the thin-screen range with $\alpha$ left as a free parameter is a strong internal check given that nothing in the fit otherwise favours that range.

To test whether the two groups of Figure~\ref{fig:alpha}a have a physical origin, Figure~\ref{fig:alpha}b compares each fitted $\alpha$ with the tail expected from the pulsar's DM alone, which is independent of our fits.
We take the expected broadening time $\tau_{\rm DM}$ from the quadratic relation of \citet{bhat2004},
\begin{equation}
  \log_{10}\left(\frac{\tau_{\rm DM}}{\rm ms}\right) = -6.46 + 0.154\,x + 1.07\,x^{2} - 3.86\log_{10}\left(\frac{\nu}{\rm GHz}\right),
  \label{eq:bhat}
\end{equation}
where $x = \log_{10}(\mathrm{DM}/\mathrm{pc\,cm^{-3}})$, with the catalogued DM \citep{manchester2005}, or the DM from our data when there is no catalogued entry.
We evaluate it at the bottom of our band, $\nu = 704$\,MHz, where tails are longest, and express it in phase bins as $N\,\tau_{\rm DM}/P$, with $N = 1024$ bins per period in order to compare with the 2-bin resolution criterion of Section~\ref{subsec:vetting}.
We discuss the result in Section~\ref{subsec:alphacut}.

Our result is also consistent with an external measurement.
Using MeerKAT data over a different band and with a different pipeline, \citet{oswald2021} report a mean index of $4.0 \pm 0.6$. 
The two analyses share no instrument nor software beyond standard PSRCHIVE and \textsc{tempo}, making their agreement stronger evidence than either alone.
We note that the samples are not disjoint, with nine of our vetted pulsars being in their sample. 
Of those nine pulsars, the indices agree as populations but not pulsar by pulsar (Section~\ref{sec:meerkat}).
\citet{sengar2026} measure $\alpha = 4.0 \pm 0.2$ and $4.0 \pm 0.1$ for two heavily scattered pulsars observed with the same receiver as ours.

\subsection{Agreement with catalogued measurements}

\begin{figure}
\centering
\includegraphics[width=\columnwidth]{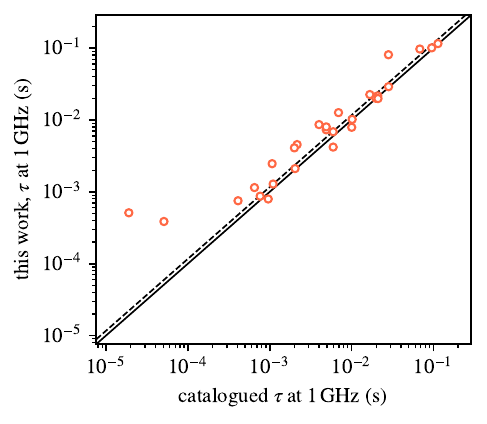}
\caption{
      Our $\tau$ measurements against values from the ATNF catalogue for the 29 pulsars in common, both referred to 1\,GHz. 
      The rank correlation is 0.97 with a median offset of $+0.07$\,dex (dashed).
}
\label{fig:cat}
\end{figure}

Twenty-nine of the 39 vetted pulsars have a catalogued scattering time in the ATNF Pulsar Catalogue \citep{manchester2005}. 
A comparison is presented in Figure~\ref{fig:cat}. 
The Spearman rank correlation, $\rho$, is $0.97$ and the median offset is $+0.07$\,dex, with our values being slightly larger. 
We interpret the fact that the catalogue entries are drawn from different instruments, frequencies and PBF conventions, and that scattering is known to vary between epochs as good agreement.
However, eight of the 29 catalogued values come from \citet{oswald2021} which are measured inside our band with the same broadening function, and hence the comparison for those pulsars is not fully independent.

The remaining 10 pulsars have no catalogued scattering measurement. 
We checked each pulsar against VizieR by name and by position. 
Seven are absent from every scattering catalogue searched: \citet{bhat2004}, \citet{krishnakumar2015}, \citet{lewandowski2015}, the MeerKAT measurements of \citet{oswald2021} as tabulated in the census of \citet{posselt2023}, the FAST scattering database of \citet{jing2025}, and the pulsar catalogue of \citet{taylor1993}.
Two pulsars (J1413$-$6307 and J1539$-$5626) carry upper limits of 1.95 and 3.39\,ms in \citet{taylor1993}, from \citet{johnston1990}, which the catalogue lists at 400\,MHz, but no measurement, and they are not included in the ATNF catalogue.
We could not find J1357$-$62 in the ATNF catalogue under that name, but the MeerKAT census of \citet{posselt2023} lists it with a position and $\mathrm{DM} = 416.8$\,pc\,cm$^{-3}$. 
A search at those coordinates returns PSR B1353$-$62 (ATNF J1356$-$6230, $\mathrm{DM} = 416.7$\,pc\,cm$^{-3}$), with which we identify it. 
Neither the ATNF catalogue nor \citet{taylor1993} carries a scattering time for that pulsar. 
Therefore, this is a new measurement.
For J1413$-$6307 our value is consistent with its limit within our band, and only exceeds this limit when extrapolated to 400\,MHz.
For J1539$-$5626 our $\tau$ exceeds the limit within our band (13\,ms at 757\,MHz, unchanged when the lowest subband is excluded); the two would agree if the limit was set at a frequency near 1.4\,GHz, which we have not been able to check.
We list these new measurements in Table~\ref{tab:new}.

\begin{table}
\centering
\caption{
      Pulse-broadening times with no previously catalogued value, referred to 1\,GHz and ordered by dispersion measure. SNR$_{\tau}$ is the significance of $\tau$ at the fitting pivot ($\simeq 1.7$\,GHz, Section~\ref{sec:method}), not $\tau_{1\,\mathrm{GHz}}$ divided by its uncertainty. 
      $^{\dagger}$J1646$-$6831 and J1844$+$00 do not survive removal of the lowest subband (Section~\ref{subsec:vetting}) and should be treated as provisional. 
      $^{\ddagger}$J1357$-$62 is PSR B1353$-$62 (ATNF J1356$-$6230); its catalogue DM was recovered through that identification, and it enters Equation~\ref{eq:relation} with the rest.
      J1312$-$6400, J1413$-$6307, J1646$-$6831, J1709$-$4401 and J1844$+$00 have tails shorter than 15 phase bins in the lowest subband and are the least reliable entries (Section~\ref{subsec:limitations}).
}
\label{tab:new}
\setlength{\tabcolsep}{4pt}
\begin{tabular}{lcccc}
\hline
PSR & DM & $\tau_{1\,\mathrm{GHz}}$ & $\alpha$ & SNR$_{\tau}$ \\
    & (pc\,cm$^{-3}$) & (ms) & & \\
\hline
J1646$-$6831$^{\dagger}$ & 41.9 & $1.22 \pm 0.16$ & $4.07 \pm 0.37$ & 3.1 \\
J1312$-$6400 & 90.7 & $2.09 \pm 0.33$ & $3.07 \pm 0.26$ & 3.8 \\
J1413$-$6307 & 121.6 & $0.53 \pm 0.02$ & $4.28 \pm 0.12$ & 11.0 \\
J1539$-$5626 & 176.0 & $4.62 \pm 0.07$ & $3.51 \pm 0.05$ & 33.9 \\
J1709$-$4401 & 226.0 & $2.24 \pm 0.10$ & $3.93 \pm 0.12$ & 9.7 \\
J1844$+$00$^{\dagger}$ & 346.6 & $0.31 \pm 0.03$ & $5.70 \pm 0.24$ & 4.8 \\
J1357$-$62$^{\ddagger}$ & 416.7 & $11.16 \pm 0.17$ & $4.91 \pm 0.07$ & 24.9 \\
J1651$-$4246 & 483.2 & $11.50 \pm 0.20$ & $5.65 \pm 0.05$ & 24.1 \\
J1832$-$0644 & 573.0 & $37.35 \pm 2.41$ & $4.67 \pm 0.14$ & 15.1 \\
J1705$-$4108 & 1077.0 & $76.07 \pm 4.61$ & $4.32 \pm 0.15$ & 12.6 \\
\hline
\end{tabular}
\end{table}

\subsection{Agreement with MeerKAT Thousand-Pulsar-Array}
\label{sec:meerkat}

While an agreement with the ATNF catalogue is reassuring, it cannot in itself validate the measurement since the catalogued values are drawn from different instruments, frequencies and pulse-broadening conventions. 
Since our own $\tau$ values span three orders of magnitude, any two reasonable sets of measurements would rank them similarly, which is what is observed with the rank correlation in that range.

To address this limitation, we also compared our results with the MeerKAT Thousand-Pulsar-Array (TPA) census.
We use the $\tau$ measurements of \citet{oswald2021}, which the TPA census of \citet{posselt2023} tabulates for 84 pulsars; they are homogeneous in terms of telescope, receiver, calibration and fitting code, while being independent from our data.
\citet{oswald2021} restricted their analysis to pulsars with single-component profiles, a selection our sample does not have.
Nine of our vetted pulsars are part of their sample, and both analyses agree at a Spearman correlation of $0.97$, a median offset of $+0.015$\,dex ($3.5$\%), and a MAD of $0.010$\,dex about that offset. Six of the nine agree to within 10\%.

The small comparison sample size of nine pulsars supports the correctness of the measurement; we cannot however claim anything on the relation itself. 
Moreover, the agreement relates to $\tau$ and not on the index. 
On a pulsar by pulsar basis, our $\alpha$ is steeper than that of TPA by a median of $0.62$, with a rank correlation of only $0.42$, even if the two population medians sit close together (3.98 against our 4.08).
This difference is far larger than either survey's formal errors (median $0.05$ for ours and $0.02$ for TPA): the typical pulsar differs by $7.6$ combined standard errors, and seven of the nine by more than two.
The formal errors on $\alpha$ therefore describe noise only, and a systematic uncertainty of order $0.6$ per pulsar should be assumed, comparable to the $0.84$ shift produced by changing the broadening function (Section~\ref{subsec:pbf}). 
This is expected behaviour of the poorly constrained parameter in a $\tau$--$\alpha$ fit.
Hence, we advise against interpreting the matching medians of Section~\ref{sec:alpha} as a per-object agreement.

\subsection{The $\tau$--DM relation}
\label{subsec:taudm}

\begin{figure}
\centering
\includegraphics[width=\columnwidth]{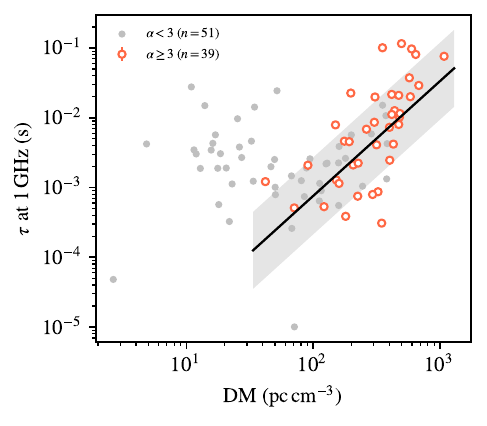}
\caption{
      The $\tau$--DM relation. 
      Orange points are the 39 vetted fits with $\alpha \geq 3$; 
      the line is Equation~\ref{eq:relation} and the band is the $\pm 0.55$\,dex intrinsic scatter.
      Grey points are the 51 fits that pass every other criterion but have $\alpha < 3$; 22 of them lie below DM $= 42$\,pc\,cm$^{-3}$, and within the range of the relation they read high against the catalogue (Section~\ref{subsec:alphacut}).
}
\label{fig:taudm}
\end{figure}

Fitting a power law in DM to the 39 vetted pulsars with $\alpha \geq 3$ returns
\begin{equation}
  \log_{10}\tau[\mathrm{s}] = (-6.41 \pm 0.78) + (1.64 \pm 0.32)\,\log_{10}\mathrm{DM},
  \label{eq:relation}
\end{equation}
with an intrinsic scatter of $0.55 \pm 0.07$\,dex about the fit, over $42 < \mathrm{DM} <
1077$\,pc\,cm$^{-3}$ (Figure~\ref{fig:taudm}). 
The intrinsic scatter is fitted together with the line, so each pulsar's weight is set by its measurement error plus that scatter; because the scatter is much larger than the errors, the pulsars are weighted almost equally.
Within our band the choice of reference frequency has little impact on the relation. 
If we refer $\tau$ to 704\,MHz or to 3\,GHz instead of 1\,GHz, the slope becomes $1.69$ or $1.50$, and the intrinsic scatter $0.55$ or $0.63$\,dex.
Extrapolating to far outside the band, differences in $\alpha$ between pulsars add scatter reaching $0.79$\,dex at 100\,MHz.
The uncertainties are 68 per cent intervals.
Other analysis choices give steeper slopes, up to $3.06 \pm 0.71$ when the selection is modelled, so the slope is determined only to within about 1.6--3.1.
Both the weighting and this range are discussed in Section~\ref{subsec:slope}.

Over our DM range, the quadratic relation of \citet{bhat2004}, fitted to a compilation of measurements from several telescopes, predicts our $\tau$ with an rms of 1.16\,dex, against 0.55\,dex for Equation~\ref{eq:relation}.
It underpredicts our $\tau$ by about 1\,dex at low DM and overpredicts by about 0.6\,dex at high DM, with the two crossing near $\mathrm{DM} \approx 400$\,pc\,cm$^{-3}$.
This difference may partly reflect our detection threshold that favours strongly scattered pulsars at low DM, and flattens the observed slope. 
Modelling the selection steepens the slope to $3.06 \pm 0.71$ (Section~\ref{subsec:slope}).

\subsection{Slope precision of the $\tau$--DM fit}
\label{subsec:slope}

The slope in Equation~\ref{eq:relation} depends on two choices not settled by the data.
Namely, giving the pulsars more equal weight lowers the slope, and correcting for the fact that only pulsars with a measurable tail enter the sample raises the slope.
Therefore, we here report the slope under each condition (Table~\ref{tab:slope}) to avoid presenting any one as ground truth.

Capping the weights is arbitrary. 
The $\tau$ uncertainties are already scaled to each fit's reduced $\chi^{2}$ (Section~\ref{subsec:vetting}), so they are not underestimated. 
They span a factor of 70 because $\tau$ is measured far more precisely for some pulsars than others.
This precision does not describe how closely each pulsar should follow the relation but instead how well each $\tau$ is known.
This is because the scatter about the relation is $\sim60$ times the typical measurement uncertainty.
Uncapped inverse-variance weighting nevertheless puts 44\% of the weight on a single pulsar.
However, with 39 points, a 5\% limit is nearly double the 2.6\% each would receive under equal weighting, and in practice 11 of the 39 sit at the ceiling and carry 55\% between them. 
Those eleven skew towards high DM, because a longer tail is measured more precisely.

The alternative is to fit the missing variance. 
In this case, for a line of intercept $c$ and slope $m$ in $\log_{10}\tau$ against $\log_{10}\mathrm{DM}$, we take each pulsar's total variance as $V_i = \sigma_{y,i}^{2} + m^{2}\sigma_{x,i}^{2} + s^{2}$, where $\sigma_{y,i}$ and $\sigma_{x,i}$ are the uncertainties of pulsar $i$ in $\log_{10}\tau$ and $\log_{10}\mathrm{DM}$, and infer the intrinsic scatter $s$ alongside $c$ and $m$. 
Because $s$ happens to be much larger than the formal errors, that fit weights the pulsars almost equally and returns $1.64 \pm 0.32$, which we adopt for Equation~\ref{eq:relation} because it needs no arbitrary cap.

Selection pushes the other way. 
A pulsar is only included into the sample if its tail is measurable, at a threshold set per pulsar by the phase resolution at the bottom of its band and by its own uncertainty. 
The margin above the threshold is $+0.69$\,dex in the low-DM half of the sample against $+1.23$\,dex in the high-DM half. 
At low DM, where $\tau$ is small, only the more strongly scattered pulsars sit above the threshold. 
The ones that remain are above the true relation, raising the low-DM end of the fit and flattening the slope.
When we account in the fit the fact that each pulsar could only be included if its $\tau$ exceeded its own detection threshold returns $3.06 \pm 0.71$.

\begin{table}
\centering
\caption{
      The same 39 pulsars under treatments we cannot rank against each other.
}
\label{tab:slope}
\setlength{\tabcolsep}{5pt}
\begin{tabular}{lcc}
\hline
treatment & slope & scatter (dex) \\
\hline
weights capped at 5\% & $2.16 \pm 0.46$ & 0.52 \\
intrinsic scatter fitted (Eq.~\ref{eq:relation}) & $1.64 \pm 0.32$ & $0.55 \pm 0.07$ \\
\quad + selection modelled                    & $3.06 \pm 0.71$ & $0.64 \pm 0.12$ \\
\quad + selection, less 3 limit cases         & $2.73 \pm 0.81$ & $0.69 \pm 0.16$ \\
\hline
\end{tabular}
\end{table}

We tested the correction on simulated samples at the observed DMs, each with its pulsar's own detection threshold.
For true slopes between 1.6 and 3.1, it raised the slope by only 0.1 to 0.5, which is much less than the 1.42 it adds to the real data.
The excess is caused by three low-DM pulsars that barely clear their thresholds (J0624$-$0424, J1312$-$6400, and J1646$-$6831 that is already marked provisional in Table~\ref{tab:new}).
Without them the corrected slope is $2.73$, but the adopted slope also rises to $2.13 \pm 0.43$. 
The low-DM end is poorly constrained whichever fit is used, and we decide not to adopt the corrected value.

In essence, we do not conclude that a specific value is right but rather that 39 pulsars from a threshold-limited sample do not determine the slope to better than the range 1.6--3.1 spanned by Table~\ref{tab:slope}. 
This range, from about 1.5 for the gamma kernel and the longest tails to 3.1 with the selection modelled, is the systematic uncertainty on Equation~\ref{eq:relation} and exceeds its statistical uncertainty. 
This is the same conclusion reached in Section~\ref{subsec:floor} from the comparison with MeerKAT, but this time from a statistical angle.

We note that two points are unaffected. 
The scatter moves only between $0.52$ and $0.69$\,dex across every row of Table~\ref{tab:slope}, including the selection correction; fitting it rather than taking the rms of the residuals also gives it an uncertainty for the first time. 
Also, the $\alpha$ cut of Section~\ref{subsec:alphacut} does not depend on the weighting nor the selection choices: 
the $\alpha < 3$ half is $0.04 \pm 0.17$, with the intrinsic scatter fitted against $-0.18 \pm 0.15$ capped, is consistent with zero.

\subsection{The $\tau$--DM slope relates to survey scattering floor}
\label{subsec:floor}

The relation fitted on the 84 measurements of \citet{oswald2021} has a slope of $0.91 \pm 0.33$, against $1.67 \pm 0.31$ for ours when fitted the same way, without weights.
Taken at face value that is a factor of two in slope, or $1.7$ standard errors with both uncertainties combined. 
Is it the case? 

To settle this question, we restrict their sample to our range in DM and find that it does not change their slope. 
However, restricting both samples in term of $\tau$ resolves the discrepancy:
above $\tau = 5$\,ms, our slope is $1.10 \pm 0.43$, while the TPA census returns $0.93 \pm 0.31$.
Cutting both samples at the same $\tau$ makes their slopes agree largely by construction, so this shows that the floor can account for the difference, not that the two slopes are equally reliable.
The reason relates to the range of $\tau$ each survey can measure. 
Our vetted sample reaches down to $\tau = 0.31$\,ms, while the smallest value in the TPA census is 2.36\,ms.
Including the low-$\tau$ objects steepens the fitted slope.
The restriction of \citet{oswald2021} to single-component profiles is a second difference between the two samples, which this test does not address.

In summary, the two surveys differ by a factor of two in fitted slope, while individual measurements agree at a median offset of $0.015$\,dex, with six of the nine within 10\%.
The difference relates to which pulsars each survey can detect.
The slope is as much a property of a survey's scattering detection threshold as a property of the interstellar medium.
Because a floor in $\tau$ flattens the fitted slope (Section~\ref{subsec:slope}), the survey with the lower floor is the less biased of the two, other things being equal, although our own floor still flattens our slope, which modelling the selection steepens to $3.06 \pm 0.71$.
Therefore, we present Equation~\ref{eq:relation} as an empirical calibration that is conditional on a sample reaching $\tau \simeq 0.3$\,ms over $42 < \mathrm{DM} < 1077$\,pc\,cm$^{-3}$. 
We expect that a survey with a higher floor would measure a shallower relation from the same sky.

\subsection{The $\tau$--DM relation only valid above the $\alpha$ cut}
\label{subsec:alphacut}

Table~\ref{tab:alphacut} splits the 90 significance-passing fits at $\alpha = 3$
(the 91st is J1605$-$5257, excluded due to its asymmetry; see Section~\ref{subsec:vetting}).

\begin{table}
\centering
\caption{
      The $\alpha$ cut, for all fits and over the DM range shared by both halves (42--383\,pc\,cm$^{-3}$; 383 is the largest DM below the cut).
      $n$ is the number of fits.
      Slopes are from the intrinsic-scatter fit of Equation~\ref{eq:relation}.
      $\rho(\mathrm{DM},\tau)$ and $\rho_{\mathrm{cat}}$ are Spearman rank correlations of $\tau$ with DM and with the catalogued $\tau$, and the offset is the median $\log_{10}$ ratio to the catalogue.
}
\label{tab:alphacut}
\setlength{\tabcolsep}{4pt}
\begin{tabular}{lccccc}
\hline
 & $n$ & slope & $\rho(\mathrm{DM},\tau)$ & $\rho_{\mathrm{cat}}$ & offset (dex) \\
\hline
$\alpha \geq 3$ & 39 & $1.64 \pm 0.32$ & $0.73$ & 0.97 & $+0.07$ \\
$\alpha < 3$    & 51 & $0.04 \pm 0.17$ & $-0.03$ & 0.04 & $+1.51$ \\
no cut    & 90 & $0.45 \pm 0.12$ & & & \\
\hline
\multicolumn{6}{l}{{\em DM 42--383\,pc\,cm$^{-3}$}} \\
$\alpha \geq 3$ & 22 & $0.85 \pm 0.60$ & 0.25 & 0.97 & +0.10 \\
$\alpha < 3$    & 29 & $0.74 \pm 0.38$ & 0.45 & 0.84 & +0.82 \\
\hline
\end{tabular}
\end{table}

Taken as a whole, the low-$\alpha$ half has no relation to DM, no correlation with the catalogue, and a median offset of $+1.51$\,dex, but these three figures are set by the 22 fits below DM $= 42$\,pc\,cm$^{-3}$, outside the range of Equation~\ref{eq:relation}.
The 10 of them with a catalogued value lie a median $5.6$\,dex above it.
Those fits are not measuring interstellar scattering: 
a tail that does not steepen towards low frequency like a propagation effect is most plausibly intrinsic profile asymmetry like J1605$-$5257 (Section~\ref{subsec:vetting}).
Over the DM range the two halves share, both follow DM with nearly the same slope ($0.74 \pm 0.38$ below the cut, $0.85 \pm 0.60$ above it) and both track the catalogue ($\rho_{\mathrm{cat}} = 0.84$ and $0.97$), but fits below the cut sit $0.82$\,dex above the catalogue, against $0.10$\,dex above the cut.
The fitted $\alpha$ also rises with the length of the tail in phase bins in the lowest subband, so within the range of the relation the cut mostly removes short, poorly resolved tails whose $\tau$ is overestimated.
This is not a cut on $\tau$ itself: over the shared DM range, and with DM held fixed, passing the cut barely depends on tail length, and the difference in tail length between the two halves as a whole comes from their different DM.
Our simulations (Section~\ref{subsec:simulation}) show that a short genuine tail on an evolving profile can also fit below $\alpha = 3$, so many of the low-$\alpha$ fits within this range are likely real scattering, measured too high, rather than something else.

Indices below 4 are common at high DM \citep{lohmer2001,lohmer2004} and are expected from screens that are truncated or confined in the transverse direction \citep{cordes2001}.
Flat scattering indices are however measured elsewhere: \citet{geyer2017} find indices below the Kolmogorov value with LOFAR, and most recently, \citet{jankowski2026} report indices between $\alpha = 0.5$ and $3.4$ in our convention ($\tau \propto \nu^{-\alpha}$) with only two compatible with Kolmogorov turbulence after fitting 12 pulsars from 10\,MHz to 2.8\,GHz, which they attribute to localised turbulence rather than to a failure of the fit.
Hence, the cut selects fits that behave like scattering in this band and sample. 
However, it does not rule out genuine indices below 3.
Measurements reported by \citet{geyer2017} and \citet{jankowski2026} are dominated by data below 200\,MHz, where scattering dominates the profile, whereas our lowest subband sits at 704\,MHz.

The fact that each half is in good agreement with the catalogue over the same DM range justifies the cut, not by the value of $\alpha$ itself.
The slope of Equation~\ref{eq:relation} nevertheless depends on it, since the 90 fits give $0.45 \pm 0.12$ without the cut (Table~\ref{tab:alphacut}).
Most of that difference comes from the 22 fits below DM $= 42$\,pc\,cm$^{-3}$.
Without them, the uncut slope is $1.31 \pm 0.20$ ($n = 68$) with a catalogue offset of $+0.25$\,dex, and the cut raises it to $1.64 \pm 0.32$ and lowers the offset to $+0.07$\,dex.
The exact threshold has little impact, as cuts at $\alpha = 2.5$ and $3.5$ give $1.50 \pm 0.26$ and $1.72 \pm 0.34$.
The fitted $\alpha$ fall into two groups (Figure~\ref{fig:alpha}a), centred at 1.14 and 3.82 (two Gaussian components are preferred over one by a difference in Bayesian information criterion, $\Delta$BIC, of 12), with the boundary at $\alpha = 2.39$ (68\% bootstrap interval 1.72--2.85).
The cut at $\alpha=3$ lies above that boundary, rejecting about 15\% of the upper group instead of adding part of the lower one.
Splitting the fits at the median $\tau$ significance, the two components are strongly preferred in the more significant half ($\Delta$BIC = 8.3) but not in the other (1.8).

As an independent check, the two groups follow the scattering expected from DM, which plays no part in the fit (Figure~\ref{fig:alpha}b).
Fits below the cut have a median expected tail of 0.008 bins at 704\,MHz, against 51 bins above it, and $\alpha$ rises with the expected tail (Spearman $\rho = 0.70$, $p = 10^{-14}$).
The same figure shows the limit of the cut.
Any tail that grows as steeply as scattering passes the cut, may it be intrinsic or not (Section~\ref{subsec:simulation}).
J2144$-$3933 is one such case.
Its DM of 3.4\,pc\,cm$^{-3}$ predicts no resolvable tail, yet it fits $\alpha = 4.13$ and fails only the resolution criterion (Section~\ref{subsec:vetting}).
Eight vetted pulsars lie in the same region, with $\alpha \geq 3$ but with an expected tail below 2 bins.
For four of them, a catalogued $\tau$ agrees with our values to within 0.5\,dex, and we take their scattering as real but stronger than DM predicts.
Of the other four, J0624$-$0424 has a catalogued $\tau$ 1.4\,dex from ours, and J1312$-$6400, J1413$-$6307 and J1646$-$6831 have no catalogue entries, while all four have fitted tails spanning only 2 to 5 bins at the lowest subband, close to the resolution limit, which could be intrinsic.
Without these four, the slope of Equation~\ref{eq:relation} is $2.08 \pm 0.46$, with the same intrinsic scatter, so the low-DM end of the relation rests partly on them.

The cut is only possible because $\alpha$ is fitted.
When fixing $\alpha=4$ and keeping everything else unchanged, 65 fits pass vetting, including 18 that a free index places below 3. 
These sit a median $0.60$\,dex above the catalogue and flatten the slope to $0.70 \pm 0.15$, while the 37 fits common to both samples are unchanged ($1.67 \pm 0.32$).
The cut is therefore a classification rule rather than a physical boundary (which we validate with simulations in Section~\ref{subsec:simulation}).
It assumes that genuine scattering in this band has $\alpha \geq 3$; a population of genuinely flat indices would be removed, although the fits removed here disagree with the catalogue.

Since other vetting rules could in principle be doing the work of the $\alpha$ cut, we applied them one at a time, following the same order as in the pipeline, and refitted the relation after each step (Table~\ref{tab:ladder}).
Through every rule that concerns the quality of the fit, the slope stays between $0.19$ and $0.50$ with $0.6$--$1.2$\,dex of scatter. 
Thus, while these rules do produce a non-zero slope --- the most significant differs from zero at the $3.5\sigma$ level --- they cannot account for the steep relation we report: their slopes are four to 11 times smaller, and the corresponding relations are too scattered to be useful. 
The slope (capped weights in Table~\ref{tab:ladder}) reaches $2.16$ only when the $\alpha$ cut is applied, which indicates that the cut drives the steep relation.

This strengthens the comparison of Table~\ref{tab:alphacut}: 
the significance, $\Delta\chi^{2}$, resolution and extrapolation rules remove 67 of the 185 fits between them, and none of them produces the relation.
One rule does, which is the one that asks whether the tail behaves like a propagation effect.
The last row in Table~\ref{tab:ladder} is the removal of J1605$-$5257 (Section~\ref{subsec:vetting}), worth $0.40\sigma$ on its own with capped weights.

\begin{table}
\centering
\caption{
      Vetting rules applied cumulatively in pipeline order, refitting the $\tau$--DM relation after each with weights capped at 5 per cent, so that every row uses the same estimator; $n$ is the number of fits remaining.
}
\label{tab:ladder}
\setlength{\tabcolsep}{4pt}
\begin{tabular}{lrrr}
\hline
after this rule & removed & $n$ & slope \\
\hline
converged                        &  7 & 178 & $0.50 \pm 0.14$ \\
no parameter at a bound          & 20 & 158 & $0.50 \pm 0.15$ \\
$\tau$ significance $\geq 3$     & 40 & 118 & $0.50 \pm 0.17$ \\
$\Delta\chi^{2} \geq 25$         &  8 & 110 & $0.19 \pm 0.09$ \\
$\tau \geq 2$ bins, lowest subband & 16 & 94 & $0.20 \pm 0.10$ \\
$\tau \leq 0.3$ turns            &  2 &  92 & $0.19 \pm 0.10$ \\
extrapolation $\leq 5\times$     &  1 &  91 & $0.19 \pm 0.10$ \\
$\alpha \geq 3$ & 51 & 40 & $1.98 \pm 0.44$ \\
J1605$-$5257 (asymmetric)        &  1 &  39 & $2.16 \pm 0.46$ \\
\hline
\end{tabular}
\end{table}

\subsection{Testing the $\alpha$ cut with simulated profiles}
\label{subsec:simulation}

We fit one intrinsic profile for the whole band.
Real profiles evolve with frequency, in component widths, separations and relative amplitudes \citep{thorsett1991,mitra2002}.
The fitted profile changes with frequency only through a common power-law scaling of the component widths, and carries no term for the other changes in profile shape, such as in component amplitudes or separations, that occur in many pulsars.
In the eventuality that such an evolution could masquerade as a scattering tail, some of the vetted fits would correspond to profile evolution rather than a growing scattering tail towards low frequency. 
Section~\ref{subsec:alphacut} shows that the two halves of the sample differ in how well they agree with the catalogue, but not what produced the tails in either. 
To settle the profile evolution question, we need a set of profiles whose true $\tau$ is known in advance. 

\citet{jankowski2026} tackle this degeneracy problem by fitting intrinsic and scattering power laws simultaneously to the pulse width as a function of frequency, separating the contributions of each directly from data. 
This direct method requires a band wide enough for the intrinsic term to be constrained where scattering is negligible, which they acquire with data from NenuFAR, LOFAR FR606, uGMRT, and NRT for a frequency range from 10\,MHz to 2.8\,GHz. 

Given the UWL bandwidth of our data, we instead simulate profile evolution without scattering, run our fitting procedure, and apply the vetting of Section~\ref{subsec:vetting}. 
The fit uses the same setup as the observational data: four von Mises components with a fitted $\beta$, 16 subbands over 704 to 4032\,MHz and 1024 phase bins.
We generate four kinds of evolution: 
(1) the trailing component grows in amplitude towards low frequency; 
(2) the two components drift apart; 
(3) the trailing component broadens; 
and finally as an adversarial case, (4) a true one-sided exponential tail whose length grows as $\nu^{-q}$ with {\bf $q \in \{0,1,2\}$}. 

Only case (4) can produce a one-sided tail at all, corresponding to the intrinsically asymmetric profile of J1605$-$5257 (Section~\ref{subsec:vetting}). 
We simulate evolution of a range of strengths, changing the evolving quantity by factors of 1.5 (below the median) to 10 (above the 90th percentile) across the band.
Across the 179 PRESS pulsars with fitted component models, the fractional amplitude of a component changes by a median factor of 2.1 between the top and the bottom of the band, and by 6.3 at the 90th percentile.
We run each of six evolution cases (the first three modes, and the tail mode with $q = 0$, 1 and 2) at six strengths, three SNR levels and with six noise realisations, giving 648 simulated profiles.
None of the 648 pass the vetting step (refer to Table~\ref{tab:simulation} for detailed results). 
In 36 of them no subband reached the SNR floor, so no fit was made.
The strongest evolution, a factor of 10 across a band spanning a factor of 5.7 in frequency, corresponds to a power-law index of about 1.3, well below the cut at 3, so these tests show that evolution of this strength cannot pass as scattering, not that the cut separates evolution from scattering in general.

\begin{table}
\centering
\caption{
      Injected profile evolution without scattering. 
      Four of 648 reach $\alpha \geq 3$ on that criterion alone and none passes vetting.
}
\label{tab:simulation}
\begin{tabular}{lccccc}
\hline
simulated & $n$ & median $\alpha$ & 95th & $\alpha \geq 3$ & vetted \\
\hline
amplitude   & 108 & 1.69 & 1.92 & 1 & 0 \\
separation  & 108 & 1.11 & 2.89 & 2 & 0 \\
width       & 108 & 0.61 & 2.03 & 1 & 0 \\
tail        & 324 & 1.00 & 2.01 & 0  & 0 \\
\hline
all         & 648 & 1.03 & 2.03 & 4 & 0 \\
\hline
\end{tabular}
\end{table}

In the adversarial case, 
injecting a one-sided tail scaling as $\nu^{-0}$, $\nu^{-1}$ and $\nu^{-2}$ returns a median fitted $\alpha$ of 0.00, 1.00 and 2.00 respectively. 
For $\nu^{-0}$, 76 of the 108 fits end within 0.01 of the lower bound of the fit, $\alpha = 0$, so that median reflects the bound, and the case shows only that the fit does not invent a steep frequency dependence; the $\nu^{-1}$ and $\nu^{-2}$ cases, with 90 fits each, are genuine recoveries.
The fit recovers the simulated index, which we interpret as $\alpha$ being a measurement of how the tail scales with frequency and not a goodness of fit. 
This shows that a tail with the wrong frequency dependence would be measured as such and rejected. 
This is a keystone argument for the validity of the claim in Section~\ref{subsec:alphacut}, which comes to light given the fact that $\alpha$ was fitted across a wide band and not assumed.

In the second test, we ask whether the cut retains genuine scattering.
We generate tails with $\alpha = 3.5$, 4.0 and 4.4, and lengths of 1 to 256 phase bins at 704\,MHz for a profile without evolution. 
We do the same for the first three evolution modes at the median (2.1) and 90th-percentile (6.3) strengths, at three SNR levels, and with three noise realisations, for a total of 1323 simulated profiles.
For profiles without evolution, none are filtered out by the $\alpha$ cut.
All scattering tail of 10 bins or more pass the vetting, with the fits recovering $\alpha$ to within $\pm 0.10$ and $\tau$ to within $\pm 0.02$\,dex (5th--95th percentiles).
Shorter scattering tails are filtered earlier in the pipeline by the resolution and significance rules.

Unmodelled evolution flattens the fitted $\alpha$ when the tail is short compared with the evolution, and ends up filtering out genuine scattering (Table~\ref{tab:completeness}).
At the median evolution strength, this happens only for tails of 4 bins or less at 704\,MHz, akin to the case of non-evolving profiles.
For strong width evolution, it extends to 30 bins, and all are retained above 100 bins.
Components that drift apart mostly fail earlier in the pipeline. 
This is due to the fitted $\beta$ reaching its bound.
Across all vetted simulated profiles, the fit underestimates $\alpha$ by 1 to 1.5\% and overestimates $\tau$ by 10 to 12\%.
For evolution as steep as scattering, the bias reaches 0.8\,dex.

\begin{table}
\centering
\caption{
      Fraction of genuine tails discarded by the $\alpha$ cut, by tail length at 704\,MHz (phase bins) and profile evolution.
}
\label{tab:completeness}
\setlength{\tabcolsep}{3.5pt}
\begin{tabular}{lccccccc}
\hline
evolution & 1 & 2 & 4 & 10 & 30 & 100 & 256 \\
\hline
none              & -- & 0.00 & 0.00 & 0.00 & 0.00 & 0.00 & 0.00 \\
amplitude $\times 2.1$  & 1.00 & 1.00 & 0.09 & 0.00 & 0.00 & 0.00 & 0.00 \\
amplitude $\times 6.3$  & 1.00 & 0.85 & 0.06 & 0.00 & 0.00 & 0.00 & 0.00 \\
width $\times 2.1$      & 1.00 & 1.00 & 0.54 & 0.00 & 0.00 & 0.00 & 0.00 \\
width $\times 6.3$      & 1.00 & 1.00 & 1.00 & 1.00 & 0.56 & 0.00 & 0.00 \\
separation $\times 6.3$ & 1.00 & 1.00 & 1.00 & 0.55 & 0.40 & 0.00 & 0.00 \\
\hline
\end{tabular}
\end{table}

None of these simulated evolving profiles passes the $\alpha$ cut, so the cut rejects gentle evolution at the cost of completeness for short tails on evolving profiles.
Of our 39 vetted pulsars, 27 have a tail of 10 bins or more at the lowest subband used, where only strong evolution still causes losses.
The significance-passing fits below $\alpha = 3$ have a median tail of 4 bins, so some of them may be genuine scattering but filtered out.

We also simulate profiles whose trailing flux grows towards low frequency as steeply as scattering.
In these, a trailing component grows in amplitude or width as $\nu^{-q}$ with $q = 3$ to 5, a component splits in two with a separation scaling as $\nu^{-q}$ with $q = 2$ to 4, or a third component appears.
This gives 171 profiles, at three SNR levels and with three noise realisations each.
Of these, 36 pass the full vetting with $\alpha$ between 3.3 and 4.8, at every SNR level, and all but one come from changes with $q \geq 3$.
The $\alpha$ cut therefore does not separate scattering from intrinsic evolution as steep as scattering, whether or not the number of components changes.
J2144$-$3933 (Section~\ref{subsec:alphacut}) is an observed case of such evolution.
In the next Section, we evaluate the impact of the choice of the broadening function.

\subsection{Impact of the broadening function choice}
\label{subsec:pbf}

In previous sections, we used a thin screen model whose broadening function is a one-sided exponential. 
The fitted $\tau$ and $\alpha$ depend on that choice \citep{geyer2016}.

To test how much results depend specifically on our choice of model, we refitted the 39 vetted pulsars with a gamma broadening function with shape parameter $k = 2$ as a simple stand-in for an extended medium, leaving everything else as is; it is not the extended-medium broadening function of \citet{williamson1972}.
The gamma broadening function is
\begin{equation}
  \mathrm{PBF}_{\Gamma}(t;\tau) =
  \begin{cases}
    \dfrac{t^{k-1}}{\Gamma(k)\,(\tau/k)^{k}}\exp\left(-\dfrac{k\,t}{\tau}\right) & \mathrm{for}\ t \geq 0, \\[10pt]
    0 & \mathrm{for}\ t < 0,
  \end{cases}
  \label{eq:pbf-gamma}
\end{equation}
where $\Gamma$ is the gamma function.
Following the same procedure as Equation~\ref{eq:pbf}, the kernel is wrapped over the period.
For $k = 2$ it rises from zero, peaks at $t = \tau/2$ and then decays.
As for the exponential, its scale $\tau/k$ sets its mean delay to $\tau$ such that $\tau$ fitted with either kernel can be compared directly.

It did not affect the relation. 
For the 39 pulsars, the slope moves from $1.64 \pm 0.32$ to $1.50 \pm 0.28$---a change of $0.44\sigma$---and the intrinsic scatter reduces from $0.55$ to $0.48$\,dex. 
Individual $\tau$ values rise by a median of $+0.086$\,dex, a factor of 1.22, which is therefore a shift in mean delay.

Neither kernel is preferred by the data, with a near 50-50 split among the two: the gamma kernel provides better fits for 19 pulsars, while the one-sided exponential favors the remaining 20. 
We therefore cannot claim that the thin screen model is preferred, and the $+0.086$\,dex offset should be carried as a systematic on the absolute $\tau$ scale, separate from the fitted uncertainties.

The kernel selection has significant impact on $\alpha$.
With the gamma kernel, $\alpha$ is reduced by a median of 0.84, with a median absolute deviation of 0.14, which corresponds to a systematic shift instead of scatter.
This has implications for the $\alpha \geq 3$ criterion: 
thirteen of the 39 pulsars fail the vetting under the broader kernel, where ten fall just below the threshold.
We must therefore interpret the threshold to be relative to the assumed broadening function and not a property of the pulsar.
The relation itself however survives the kernel change, with 
the slope being $1.78 \pm 0.44$ with the exponential and $1.67 \pm 0.37$ with the gamma function for the 26 vetted pulsars.

\section{Discussion}
\label{sec:discussion}

\subsection{A systematic in the fitted dispersion offset}
\label{subsec:ddm}

Seventy-seven of the 91 fits return a negative $\Delta\mathrm{DM}$, where profiles appear slightly over-dedispersed (two-sided binomial $p = 1.0 \times 10^{-11}$).
This is not due to DM variation between the catalogue epoch and ours. 
In such a case, DM would scatter in either direction. 
It is instead a constant fraction of DM, since $\Delta\mathrm{DM}/\mathrm{DM}$ does not correlate with DM ($\rho = -0.10$, $p = 0.36$), with a median of $-0.31\%$.
The size of the error and its character hints to a multiplicative factor in the de-dispersion applied to the data, not to astrophysics nor to a per-pulsar catalogue error.
We have not yet identified the cause. 
The difference between the two values of the dispersion constant in common use is 0.014\%, an order of magnitude too small to account for the discrepancy.

On the positive, we find no sign that this propagates into $\tau$.
Using the catalogue as an independent measurement, pulsars with larger dispersion offsets are not the ones whose $\tau$ disagrees.
As a control, we refitted every pulsar with $\Delta\mathrm{DM}$ fixed at zero.
Only 13 of the 39 vetted fits survive vetting, $\tau$ falls by a median of $0.30$\,dex (interquartile range $-0.92$ to $-0.09$\,dex), and the fitted $\alpha$ falls by a median of $0.9$, several to values between 0 and 1.5, where the tail no longer behaves like scattering.

Pulsars with a larger dispersion offset show a larger change in $\tau$ ($\rho = 0.48$, $p = 0.002$).
This is because the tail takes up the dispersion delay that the model no longer fits.
Against the catalogue, the fits with $\Delta\mathrm{DM}$ held at zero agree less well (median offset $-0.15$\,dex, $\rho = 0.81$, against $+0.07$\,dex and $\rho = 0.97$ for the joint fit, over the same 29 pulsars), and the scatter about the relation rises from $0.55$ to $0.76$\,dex.
Fitting the dispersion offset jointly therefore removes a bias rather than introducing one; the small positive offset that remains is of the size our simulations predict for profile evolution (Section~\ref{subsec:simulation}).
This is the strength of the joint fit: a dispersion error delays the profile without making it asymmetric while scattering will convolve towards asymmetry, and the fit uses the whole profile in every subband. 
We therefore report only $\tau$, and avoid to interpret $\Delta\mathrm{DM}$.
Our model shares one intrinsic profile across the band, so any frequency-dependent change in the relative amplitudes of profile components simply shifts the centroid and gets absorbed by $\Delta\mathrm{DM}$.

\subsection{Predicting $\tau$ at a given DM}
\label{subsec:scatter}

Equation~\ref{eq:relation} has an intrinsic scatter of $0.55$\,dex --- a factor of 3.5 in $\tau$ at fixed DM, which barely moves with the analysis choices (Section~\ref{subsec:slope}), unlike the slope. 
To predict the scattering of an individual source, the spread about the relation matters more than its exact median over most of our DM range; only near its low end are the two comparable.
A user predicting the scattering of a new source at a given DM needs the distribution of plausible $\tau$, not its median; a factor of 3.5 is the difference between a detectable and an undetectable pulse for a marginal source.

For the 29 vetted pulsars with a catalogued $\tau$, the residuals of our values and of the catalogued values about their own power laws in DM are correlated with a Pearson coefficient of $r = 0.90$.
The catalogued values come from nine studies with other telescopes and epochs (e.g. \citealt{bhat2004,krishnakumar2015,oswald2021}), so a pulsar that lies above or below the relation does so in both data sets.
The scatter the two share, $0.54$\,dex (95\% bootstrap range $0.38$--$0.65$), therefore reflects the lines of sight rather than the measurements.
Over these 29 pulsars our residuals have an rms of $0.52$\,dex and the catalogued ones $0.61$\,dex; the part not shared, about $0.3$\,dex in quadrature ($0.08$--$0.38$), is in the catalogued values and comes from pulsars with short tails, where either data set may be in error, and is not detectable for the 20 pulsars whose tails span at least 15 phase bins in the lowest subband.
Selection, the choice of broadening function, unmodelled profile structure and variability between epochs may still contribute to the shared part.
It is not, however, explained by current models of the ionised ISM, evaluated at the catalogue DM of each of our 39 sightlines. 
NE2025 \citep{ocker2026} predicts our $\tau$ with no median offset ($+0.03$\,dex, against $+0.54$\,dex for NE2001, \citealt{cordes2002,ocker2024}, whose underprediction it was in part designed to correct), but leaves $0.87$\,dex of residual, more than the $0.55$\,dex about Equation~\ref{eq:relation} itself.
Its offset also changes with DM, from $+0.22$\,dex in the low-DM half of the sample to $-0.03$\,dex in the high-DM half, as expected from its steeper dependence on DM.
Whether the remainder tracks modelled structure is unresolved at this sample size: our residual correlates only weakly with each model's residual about its own DM trend, and the two models place that correlation in different halves of a split by signal-to-noise. 
YMW16 \citep{yao2017} cannot address the question, its $\tau$ being a function of DM alone: it varies by $0.013$\,dex about its own DM trend, against $0.6$\,dex for either NE model. 
All three are also steeper in DM than we measure ($4.6$, $3.7$ and $4.2$ for NE2001, NE2025 and YMW16, against our $1.64$), and NE2001 and NE2025 are calibrated partly on scattering measurements like ours, so the comparison is not fully independent.

\subsection{Limitations}
\label{subsec:limitations}

Since our intrinsic profile is composed of a small number of von Mises components shared across the band, it cannot represent frequency-dependent profile evolution beyond a common power-law scaling of the component widths.
The $\Delta\mathrm{DM}$ discussion above is one consequence.
Our simulation tests (Section~\ref{subsec:simulation}) show that such evolution alone never passes vetting when it is as gentle as in most of our sample.
It does however flatten the fitted $\alpha$ of a short genuine scattering tail, so that the $\alpha$ cut discards some real scattering. 
It also raises the recovered $\tau$ by 0.04 to 0.14\,dex depending on evolution scenario, and by 0.28\,dex for the few fits with drifting components that pass.
Evolution as steep as scattering (e.g., a trailing component that grows steeply or splits off) can pass the vetting and the $\alpha$ cut. 
If combined with a genuine tail, $\tau$ can be overestimated by as much as 0.8\,dex.

We assume a thin screen with an exponential PBF, and we tested the extended-medium case in Section~\ref{subsec:pbf} but did not test all possible cases such as an anisotropic geometry or a distribution of screens along the line of sight. 
We note that fitting a thick screen as thin would produce a positive dispersion offset, and our results show the opposite. 

Short tails are the least reliable of our measurements.
The 14 vetted fits whose tail spans fewer than 15 phase bins in the lowest subband sit a median of $+0.32$\,dex above the catalogue (all nine with a catalogued value sit above it), against $+0.02$\,dex for the 25 fits with longer tails (20 with a catalogued value).
These short tails make up the low-DM end of the relation, spanning $42 < \mathrm{DM} < 401$\,pc\,cm$^{-3}$, whereas the longer tails span $150 < \mathrm{DM} < 1077$\,pc\,cm$^{-3}$.
Fitted to the longer tails alone, the slope is $1.53 \pm 0.49$, consistent with Equation~\ref{eq:relation}.
The relation is also curved: without weights, the slope is $0.81 \pm 0.50$ in the low-DM half of the sample and $3.05 \pm 1.11$ in the high-DM half, and a quadratic term in $\log_{10}\mathrm{DM}$ is $1.46 \pm 0.73$, as the quadratic relation of \citet{bhat2004} also suggests.
Therefore, the slope of Equation~\ref{eq:relation} is primarily set by the high-DM end; a single power law is only an approximation over this range.
Five of the ten new measurements in Table~\ref{tab:new} have tails shorter than 15 bins, two of them close to the two-bin threshold, and are less reliable than the rest.

The fainter pulsars sit above the relation, by a median $0.31$\,dex for the fainter half.
Their offset from the catalogue does not depend on signal-to-noise, and both halves give the same slope, scatter and median $\alpha$, so this reflects which faint pulsars enter the sample rather than a bias in the measurement.
It is consistent with selection: among faint pulsars, only those with a tail long enough to measure enter the sample.

Finally, the sample is not flux-limited or otherwise well defined.
Our dataset is limited to our PRESS set of pulsars with processed products at the time of writing.
Therefore, the relation should not be read as representative of a complete population.

\section{Conclusions}
\label{sec:conclusions}

We here measured pulse-broadening for 39 southern pulsars across multiple epochs from a single continuous 704--4032\,MHz band with Murriyang, the CSIRO Parkes Radio Telescope, and its UWL receiver. 
We fitted the scattering time, its power-law index and a dispersion offset jointly across the whole band.
The derived relation is an empirical calibration specific to sample and is conditional on the assumed scattering model, the $\alpha \geq 3$ vetting and an effective detection floor of $\tau \simeq 0.3$\,ms.
It is not a population-wide $\tau$--DM law.

\begin{enumerate}
\item The fitted index has a median of $\alpha = 4.08$ with $\alpha$ free, consistent with turbulent scattering (4 for a Gaussian-correlated medium, 4.4 for Kolmogorov turbulence), for the exponential broadening function assumed.

\item We obtain a relation of $\log_{10}\tau[\mathrm{s}] = (-6.41 \pm 0.78) + (1.64 \pm 0.32)\log_{10}\mathrm{DM}$, steepening to $3.06 \pm 0.71$ when the selection is modelled, 
      with an intrinsic scatter of $0.55$\,dex, and our $\tau$ agree with catalogued values at $+0.07$\,dex with $\rho = 0.97$. 
      The statistical error is smaller than the systematic error, given by the spread in slope across fitting choices (weights, source selection) that cannot be distinguished from the data.
      The scatter stays within $0.48$--$0.69$\,dex throughout.

\item The relation requires $\alpha \geq 3$;
      fits below this threshold either lie below the DM range of the relation, where they are not measuring scattering, or, within that range, sit $0.82$\,dex above the catalogue, motivating fitting for $\alpha$ instead of assuming it.

\item Simulated profile evolution without scattering, up to a factor of 10 across the band, never passed the vetting (0 of 648), and simulated tails scaling as $\nu^{-1}$ and $\nu^{-2}$ return their own power-law index; hence $\alpha$ measures how the tail scales with frequency.
      Simulated evolution as steep as scattering, however, passed the vetting in 36 of 171 profiles with $\alpha$ between 3.3 and 4.8, so the $\alpha$ cut does not exclude such evolution.
      Simulated genuine scattering tails all pass the $\alpha$ cut for non-evolving profiles, while simulated evolving profiles with short tails are discarded; a trade-off between completeness and reliability.

\item Repeating the fitting process with an extended-medium broadening function moved the slope by $0.44\sigma$ and raised $\tau$ by a factor of $1.22$. 
      The fits showed no preference for either kernel, implying a systematic on the absolute $\tau$ scale.
      Moreover, given that $\alpha$ lowers by $0.84$ with the broader kernel, the $\alpha \geq 3$ criterion is defined relative to the assumed kernel.

\item Ten of the 39 vetted pulsars have no previously catalogued scattering measurement.

\item The jointly fitted dispersion offset should not be read as a measurement of DM.
      Fitting the dispersion offset is necessary: with it held at zero, 26 of the 39 fits fail vetting and $\tau$ falls by a median $0.30$\,dex, in worse agreement with the catalogue.

\item Taken together, these results show that the slope of any fitted $\tau$--DM relation, including ours, is set as much by the data set and its analysis as by the interstellar medium, and that the distribution of $\tau$ at a given DM, rather than its median, is the quantity to use when forecasting the scattering of a new source.

\end{enumerate}

\begin{acknowledgements}

This work was performed on the OzSTAR national facility at Swinburne University of Technology under projects {\tt oz146} (PI: van Straten) and {\tt oz412} (PI: Vohl). The OzSTAR program receives funding in part from the Astronomy National Collaborative Research Infrastructure Strategy (NCRIS) allocation provided by the Australian Government, and from the Victorian Higher Education State Investment Fund (VHESIF) provided by the Victorian Government.

Claude Code (Anthropic), running models Opus 5, Opus 5.5 and, for minor tasks, Haiku 5.5, was used between August and November 2026 under DV's direction and oversight to write post-processing and analysis code, including the joint scattering-tail and $\delta$DM fitter and the fits, tables and figures of this work; to revise the text of the manuscript; and to review the manuscript and check its references. The observations, the design and application of the data reduction, and the interpretation are the work of the authors.

This work has made use of data from the Parkes Large Program {\tt P1052} (Pulsar Radio Emission Statistics Survey; PI: van Straten). 
Murriyang, CSIRO’s Parkes radio telescope, is part of the Australia Telescope National Facility (\url{https://ror.org/05qajvd42}) which is funded by the Australian Government for operation as a National Facility managed by CSIRO. We acknowledge the Wiradjuri people as the Traditional Owners of the Observatory site.

We extend our thanks to all members of the broader PRESS team---particularly to Willem van Straten and Caterina Tiburzi---for their contributions to survey planning and coordination, observing or early data reduction.

AS acknowledges funding from the National Science Centre, Poland, under grant no. 2023/51/B/ST9/00291.
LSO acknowledges support from the EPSRC Stephen Hawking Fellowship grant EP/Z534730/1.

\end{acknowledgements}

\section*{Data availability}
The PRESS observations are the subject of a separate data release by the collaboration.
Other high-level data underlying this article will be shared on reasonable request to the corresponding author.

\bibliographystyle{format/aa}
\bibliography{refs}

\begin{appendix}
\section{Vetted fits}

\begin{table*}
\centering
\caption{
      Fits of the 39 vetted pulsars.
      Galactic longitude $l$, Galactic latitude $b$ and DM are catalogue values \citep{manchester2005}.
      $\tau_{1\,\mathrm{GHz}}$ is referred to 1\,GHz with the fitted $\alpha$.
      $n_{\rm sub}$ is the number of subbands in the fit.
      SNR$_{\tau}$ is the significance of $\tau$ at the fitting pivot, as in Table~\ref{tab:new}.
      $\tau_{\rm cat}$ is the catalogued scattering time at 1\,GHz.
      Notes: n, no catalogued $\tau$ (Table~\ref{tab:new}); d, below the significance threshold with the lowest subband removed (Section~\ref{subsec:vetting}); s, tail shorter than 15 phase bins in the lowest subband (Section~\ref{subsec:limitations}).
      The fits of all 185 pulsars are available in machine-readable form.
}
\label{tab:sample}
\begin{tabular}{llrrrcccrrl}
\hline
Name &  & $l$ & $b$ & DM & $\tau_{1\,\mathrm{GHz}}$ & $\alpha$ & $n_{\rm sub}$ & SNR$_{\tau}$ & $\tau_{\rm cat}$ & notes \\
   (J2000.0) &  (B1950.0) & (deg) & (deg) & (pc\,cm$^{-3}$) & (ms) & & & & (ms) & \\
\hline
J0624$-$0424 & B0621$-$04 & 213.79 & $-8.04$ & 70.8 & $0.51 \pm 0.07$ & $4.69 \pm 0.39$ & 16 & 3.1 & 0.019 & ds \\
J0646$+$0905 & -- & 204.27 & $3.05$ & 149.7 & $7.91 \pm 0.13$ & $4.65 \pm 0.05$ & 16 & 25.3 & 10 & -- \\
J0908$-$4913 & B0906$-$49 & 270.27 & $-1.02$ & 180.2 & $0.39 \pm 0.01$ & $3.64 \pm 0.10$ & 15 & 14.8 & 0.051 & s \\
J1114$-$6100 & B1112$-$60 & 291.44 & $-0.32$ & 680.3 & $29.07 \pm 0.52$ & $3.82 \pm 0.03$ & 14 & 46.2 & 28.3 & -- \\
J1157$-$6224 & B1154$-$62 & 296.71 & $-0.20$ & 324.3 & $0.87 \pm 0.06$ & $3.30 \pm 0.14$ & 16 & 8.0 & 0.763 & s \\
J1306$-$6617 & B1303$-$66 & 304.46 & $-3.46$ & 438.2 & $12.66 \pm 0.16$ & $4.37 \pm 0.05$ & 16 & 32.3 & 6.92 & -- \\
J1312$-$6400 & -- & 305.20 & $-1.23$ & 90.7 & $2.09 \pm 0.33$ & $3.07 \pm 0.26$ & 16 & 3.8 & -- & ns \\
J1338$-$6204 & B1334$-$61 & 308.37 & $0.31$ & 643.0 & $80.89 \pm 0.80$ & $3.52 \pm 0.03$ & 16 & 84.2 & 28.2 & -- \\
J1357$-$62 & B1353$-$62 & 310.41 & $-0.59$ & 416.7 & $11.16 \pm 0.17$ & $4.91 \pm 0.07$ & 16 & 24.9 & -- & n \\
J1359$-$6038 & B1356$-$60 & 311.24 & $1.13$ & 293.8 & $0.80 \pm 0.01$ & $4.14 \pm 0.03$ & 16 & 47.2 & 0.958 & -- \\
J1413$-$6307 & B1409$-$62 & 312.05 & $-1.72$ & 121.6 & $0.53 \pm 0.02$ & $4.28 \pm 0.12$ & 16 & 11.0 & -- & ns \\
J1539$-$5626 & B1535$-$56 & 324.62 & $-0.81$ & 176.0 & $4.62 \pm 0.07$ & $3.51 \pm 0.05$ & 16 & 33.9 & -- & n \\
J1600$-$5044 & B1557$-$50 & 330.69 & $1.63$ & 262.8 & $6.86 \pm 0.02$ & $4.09 \pm 0.01$ & 14 & 146.5 & 5.95 & -- \\
J1633$-$4453 & B1630$-$44 & 338.73 & $1.98$ & 472.2 & $20.95 \pm 0.21$ & $4.20 \pm 0.03$ & 16 & 95.7 & 19.6 & -- \\
J1633$-$5015 & B1629$-$50 & 334.70 & $-1.57$ & 399.0 & $7.29 \pm 0.05$ & $3.60 \pm 0.03$ & 14 & 52.3 & 4.9 & -- \\
J1644$-$4559 & B1641$-$45 & 339.19 & $-0.19$ & 478.7 & $10.19 \pm 0.02$ & $3.99 \pm 0.01$ & 16 & 261.4 & 10.2 & -- \\
J1646$-$6831 & B1641$-$68 & 321.84 & $-14.83$ & 41.9 & $1.22 \pm 0.16$ & $4.07 \pm 0.37$ & 16 & 3.1 & -- & nds \\
J1651$-$4246 & B1648$-$42 & 342.46 & $0.92$ & 483.2 & $11.50 \pm 0.20$ & $5.65 \pm 0.05$ & 16 & 24.1 & -- & n \\
J1653$-$3838 & B1650$-$38 & 345.88 & $3.27$ & 206.5 & $2.11 \pm 0.06$ & $3.99 \pm 0.07$ & 15 & 21.4 & 2.04 & -- \\
J1653$-$4249 & -- & 342.64 & $0.63$ & 416.1 & $21.62 \pm 0.72$ & $4.16 \pm 0.08$ & 12 & 23.6 & 20.9 & -- \\
J1701$-$3726 & B1658$-$37 & 347.76 & $2.83$ & 303.4 & $8.62 \pm 0.15$ & $3.31 \pm 0.05$ & 16 & 27.8 & 4 & s \\
J1705$-$4108 & -- & 345.29 & $-0.04$ & 1077.0 & $76.07 \pm 4.61$ & $4.32 \pm 0.15$ & 12 & 12.6 & -- & n \\
J1707$-$4053 & B1703$-$40 & 345.72 & $-0.20$ & 351.8 & $100.82 \pm 0.89$ & $4.13 \pm 0.02$ & 13 & 94.3 & 95.2 & -- \\
J1709$-$4401 & -- & 343.47 & $-2.41$ & 226.0 & $2.24 \pm 0.10$ & $3.93 \pm 0.12$ & 14 & 9.7 & -- & ns \\
J1717$-$3425 & B1714$-$34 & 352.12 & $2.02$ & 583.5 & $20.04 \pm 0.87$ & $4.08 \pm 0.19$ & 16 & 10.7 & 19.8 & -- \\
J1717$-$4054 & B1713$-$40 & 346.76 & $-1.89$ & 306.9 & $19.86 \pm 0.33$ & $3.85 \pm 0.05$ & 14 & 33.6 & 21 & -- \\
J1721$-$3532 & B1718$-$35 & 351.69 & $0.67$ & 496.8 & $115.56 \pm 1.70$ & $4.10 \pm 0.02$ & 11 & 134.6 & 113 & -- \\
J1739$-$3131 & B1736$-$31 & 357.10 & $-0.22$ & 596.9 & $97.07 \pm 2.01$ & $4.72 \pm 0.05$ & 14 & 48.7 & 68.2 & -- \\
J1740$-$3015 & B1737$-$30 & 358.29 & $0.24$ & 151.9 & $1.28 \pm 0.03$ & $4.28 \pm 0.09$ & 15 & 15.8 & 1.1 & s \\
J1743$-$3150 & B1740$-$31 & 357.30 & $-1.15$ & 192.2 & $4.54 \pm 0.35$ & $3.41 \pm 0.15$ & 16 & 7.1 & 2.16 & s \\
J1823$-$1115 & B1820$-$11 & 19.77 & $0.95$ & 428.6 & $4.19 \pm 0.25$ & $5.05 \pm 0.15$ & 15 & 7.2 & 5.95 & d \\
J1824$-$1945 & B1821$-$19 & 12.28 & $-3.11$ & 224.3 & $0.75 \pm 0.01$ & $3.46 \pm 0.03$ & 16 & 54.3 & 0.41 & s \\
J1830$-$1059 & B1828$-$11 & 20.81 & $-0.48$ & 159.7 & $1.15 \pm 0.16$ & $3.88 \pm 0.48$ & 16 & 3.4 & 0.651 & ds \\
J1832$-$0644 & -- & 24.81 & $1.07$ & 573.0 & $37.35 \pm 2.41$ & $4.67 \pm 0.14$ & 14 & 15.1 & -- & n \\
J1836$-$1008 & B1834$-$10 & 22.26 & $-1.41$ & 315.9 & $4.09 \pm 0.05$ & $3.37 \pm 0.04$ & 16 & 40.9 & 2 & -- \\
J1844$+$00 & -- & 32.62 & $1.88$ & 346.6 & $0.31 \pm 0.03$ & $5.70 \pm 0.24$ & 16 & 4.8 & -- & nds \\
J1853$+$0545 & -- & 38.35 & $2.06$ & 197.9 & $22.58 \pm 0.66$ & $4.02 \pm 0.06$ & 10 & 38.3 & 16.7 & -- \\
J1901$+$0331 & B1859$+$03 & 37.21 & $-0.64$ & 401.2 & $2.46 \pm 0.03$ & $3.61 \pm 0.03$ & 16 & 41.6 & 1.07 & s \\
J1906$+$0641 & B1904$+$06 & 40.60 & $-0.30$ & 472.1 & $8.02 \pm 0.16$ & $3.49 \pm 0.05$ & 14 & 37.8 & 4.9 & -- \\
\hline

\end{tabular}
\end{table*}

\section{Observing epochs}

\begin{table*}
\centering
\caption{
      {\bf Observing epochs of the 185 pulsars fitted in this work, 504 in total.
      $N_{\rm ep}$ is the number of epochs, and first and last are the UTC dates of the first and last epoch.
      Asterisks mark the 39 vetted pulsars of Table~\ref{tab:sample}.}
}
\label{tab:epochs}
\def\dashedrule{\leavevmode\xleaders\hbox to 5pt{\hss\vrule height 2.4pt depth -2pt width 3pt\hss}\hfill\kern0pt}
\def\solidrule{\leavevmode\leaders\hrule height 2.4pt depth -2pt\hfill\kern0pt}
\small
\setlength{\tabcolsep}{2.5pt}
\begin{tabular}{lrcc@{\hspace{9pt}}c@{\hspace{9pt}}lrcc@{\hspace{9pt}}c@{\hspace{9pt}}lrcc}
\multicolumn{4}{@{}c@{}}{\solidrule} & & \multicolumn{4}{@{}c@{}}{\dashedrule} & & \multicolumn{4}{@{}c@{}}{\dashedrule} \\[-1.2ex]
Name & $N_{\rm ep}$ & first & last & & Name & $N_{\rm ep}$ & first & last & & Name & $N_{\rm ep}$ & first & last \\
\cline{1-4} \cline{6-9} \cline{11-14}
\noalign{\vskip 2pt}
J0034$-$0721 & 6 & 2020-04-09 & 2021-03-15 & & J1224$-$6407 & 1 & 2020-05-23 & -- & & J1740$+$1311 & 3 & 2020-07-02 & 2020-11-27 \\
J0134$-$2937 & 1 & 2020-05-23 & -- & & J1243$-$6423 & 1 & 2020-05-23 & -- & & J1740$-$3015$^{\ast}$ & 1 & 2020-12-22 & -- \\
J0151$-$0635 & 9 & 2021-04-01 & 2021-09-21 & & J1306$-$6617$^{\ast}$ & 4 & 2020-10-01 & 2021-01-03 & & J1741$-$3927 & 1 & 2020-07-24 & -- \\
J0152$-$1637 & 2 & 2020-04-13 & 2021-01-11 & & J1307$-$6318 & 6 & 2020-11-01 & 2021-02-28 & & J1743$-$3150$^{\ast}$ & 3 & 2020-11-18 & 2021-06-02 \\
J0255$-$5304 & 2 & 2020-04-10 & 2020-04-30 & & J1312$-$6400$^{\ast}$ & 11 & 2020-10-07 & 2021-06-15 & & J1745$-$3040 & 1 & 2020-07-24 & -- \\
J0304$+$1932 & 5 & 2020-05-02 & 2021-01-11 & & J1320$-$3512 & 1 & 2020-07-17 & -- & & J1751$-$4657 & 1 & 2021-02-08 & -- \\
J0401$-$7608 & 14 & 2020-06-09 & 2021-02-28 & & J1326$-$5859 & 2 & 2020-05-23 & 2020-10-17 & & J1752$-$2806 & 1 & 2020-12-22 & -- \\
J0437$-$4715 & 1 & 2020-05-02 & -- & & J1326$-$6700 & 1 & 2021-10-21 & -- & & J1757$-$2421 & 1 & 2020-04-09 & -- \\
J0448$-$2749 & 1 & 2020-04-10 & -- & & J1327$-$6222 & 1 & 2020-08-14 & -- & & J1807$-$0847 & 1 & 2020-04-09 & -- \\
J0452$-$1759 & 1 & 2020-04-10 & -- & & J1328$-$4357 & 1 & 2020-07-17 & -- & & J1812$-$1733 & 1 & 2020-07-24 & -- \\
J0536$-$7543 & 5 & 2020-05-29 & 2021-02-28 & & J1338$-$6204$^{\ast}$ & 2 & 2021-01-25 & 2021-04-05 & & J1817$-$3618 & 3 & 2021-01-18 & 2021-04-04 \\
J0601$-$0527 & 9 & 2020-05-09 & 2021-03-15 & & J1357$-$62$^{\ast}$ & 1 & 2020-08-14 & -- & & J1817$-$3837 & 1 & 2020-11-18 & -- \\
J0624$-$0424$^{\ast}$ & 10 & 2021-04-01 & 2021-10-06 & & J1359$-$6038$^{\ast}$ & 1 & 2021-10-21 & -- & & J1819$+$1305 & 2 & 2020-11-24 & 2020-11-27 \\
J0627$+$0649 & 10 & 2021-07-02 & 2021-10-21 & & J1401$-$6357 & 2 & 2021-01-03 & 2021-02-17 & & J1820$-$0427 & 1 & 2020-07-02 & -- \\
J0630$-$2834 & 2 & 2020-05-29 & 2020-06-12 & & J1410$-$7404 & 2 & 2020-12-14 & 2021-01-03 & & J1823$-$1115$^{\ast}$ & 2 & 2020-10-25 & 2021-02-03 \\
J0646$+$0905$^{\ast}$ & 1 & 2020-05-30 & -- & & J1413$-$6307$^{\ast}$ & 6 & 2021-02-17 & 2021-08-04 & & J1823$-$3106 & 1 & 2020-04-01 & -- \\
J0656$-$2228 & 2 & 2020-05-09 & 2020-05-30 & & J1428$-$5530 & 1 & 2020-10-01 & -- & & J1824$-$1945$^{\ast}$ & 1 & 2020-04-01 & -- \\
J0659$+$1414 & 4 & 2020-06-12 & 2021-01-11 & & J1430$-$6623 & 1 & 2020-10-17 & -- & & J1825$-$0935 & 2 & 2020-07-30 & 2020-11-18 \\
J0729$-$1836 & 10 & 2021-04-01 & 2021-09-29 & & J1456$-$6843 & 1 & 2020-05-23 & -- & & J1825$-$1446 & 2 & 2021-07-05 & 2021-07-15 \\
J0738$-$4042 & 1 & 2020-06-19 & -- & & J1522$-$5829 & 1 & 2020-12-21 & -- & & J1829$-$1751 & 1 & 2020-04-01 & -- \\
J0742$-$2822 & 1 & 2020-05-09 & -- & & J1534$-$5334 & 2 & 2020-12-21 & 2021-01-18 & & J1830$-$1059$^{\ast}$ & 2 & 2020-04-09 & 2020-04-13 \\
J0749$-$68 & 2 & 2020-08-24 & 2020-08-30 & & J1535$-$4114 & 2 & 2021-01-18 & 2021-02-03 & & J1832$-$0644$^{\ast}$ & 1 & 2020-07-30 & -- \\
J0758$-$1528 & 1 & 2020-06-12 & -- & & J1539$-$5626$^{\ast}$ & 1 & 2021-10-21 & -- & & J1832$-$0827 & 2 & 2020-10-25 & 2020-11-27 \\
J0818$-$3232 & 4 & 2020-05-09 & 2021-03-15 & & J1543$-$0620 & 4 & 2021-08-04 & 2021-09-30 & & J1835$-$1020 & 2 & 2021-05-16 & 2021-06-02 \\
J0820$-$1350 & 2 & 2020-06-12 & 2020-06-19 & & J1550$-$5418 & 3 & 2020-07-24 & 2021-07-15 & & J1836$-$1008$^{\ast}$ & 2 & 2020-06-09 & 2020-11-27 \\
J0823$+$0159 & 2 & 2020-06-05 & 2021-01-11 & & J1555$-$3134 & 1 & 2020-08-14 & -- & & J1840$-$0809 & 2 & 2020-12-22 & 2021-03-28 \\
J0835$-$4510 & 1 & 2021-10-21 & -- & & J1559$-$4438 & 1 & 2021-10-21 & -- & & J1843$-$0000 & 1 & 2020-08-05 & -- \\
J0837$+$0610 & 3 & 2020-06-05 & 2020-06-19 & & J1600$-$5044$^{\ast}$ & 1 & 2021-10-21 & -- & & J1844$+$00$^{\ast}$ & 1 & 2020-07-02 & -- \\
J0837$-$4135 & 3 & 2020-05-09 & 2020-11-01 & & J1602$-$5100 & 1 & 2021-01-25 & -- & & J1846$-$7403 & 7 & 2020-10-17 & 2021-02-03 \\
J0846$-$3533 & 4 & 2020-05-09 & 2020-07-22 & & J1604$-$4909 & 1 & 2020-08-14 & -- & & J1847$-$0402 & 3 & 2020-04-22 & 2020-06-09 \\
J0856$-$6137 & 2 & 2020-06-24 & 2020-07-22 & & J1605$-$5257 & 1 & 2021-01-25 & -- & & J1848$-$0123 & 1 & 2020-08-05 & -- \\
J0902$-$6325 & 3 & 2020-08-30 & 2020-09-17 & & J1622$-$4950 & 5 & 2021-02-03 & 2021-09-04 & & J1852$-$0635 & 1 & 2020-07-02 & -- \\
J0907$-$5157 & 1 & 2021-10-21 & -- & & J1630$-$4733 & 1 & 2020-12-22 & -- & & J1853$+$0545$^{\ast}$ & 1 & 2020-04-09 & -- \\
J0908$-$1739 & 1 & 2020-06-05 & -- & & J1633$-$4453$^{\ast}$ & 4 & 2021-01-18 & 2021-09-04 & & J1900$-$2600 & 2 & 2020-04-13 & 2020-07-02 \\
J0908$-$4913$^{\ast}$ & 1 & 2021-10-21 & -- & & J1633$-$5015$^{\ast}$ & 1 & 2020-08-14 & -- & & J1901$+$0331$^{\ast}$ & 4 & 2020-11-27 & 2021-09-21 \\
J0909$-$7212 & 3 & 2020-08-24 & 2020-08-30 & & J1644$-$4559$^{\ast}$ & 1 & 2020-10-17 & -- & & J1901$+$0435 & 1 & 2020-05-26 & -- \\
J0922$+$0638 & 1 & 2020-06-05 & -- & & J1645$-$0317 & 1 & 2020-07-30 & -- & & J1903$+$0135 & 1 & 2020-07-02 & -- \\
J0924$-$5814 & 1 & 2020-10-07 & -- & & J1646$-$6831$^{\ast}$ & 5 & 2020-10-17 & 2021-09-16 & & J1906$+$0641$^{\ast}$ & 1 & 2020-04-22 & -- \\
J0934$-$5249 & 2 & 2020-12-08 & 2020-12-14 & & J1651$-$4246$^{\ast}$ & 1 & 2021-02-08 & -- & & J1912$+$2104 & 3 & 2020-04-13 & 2020-04-30 \\
J0942$-$5552 & 2 & 2020-09-10 & 2020-09-24 & & J1651$-$5222 & 1 & 2020-12-22 & -- & & J1913$-$0440 & 1 & 2020-08-05 & -- \\
J0942$-$5657 & 10 & 2021-04-05 & 2021-09-07 & & J1652$-$2404 & 1 & 2021-09-30 & -- & & J1914$+$0219 & 1 & 2020-11-24 & -- \\
J0952$-$3839 & 2 & 2020-09-24 & 2020-12-08 & & J1653$-$3838$^{\ast}$ & 2 & 2020-10-17 & 2021-01-18 & & J1917$+$1353 & 1 & 2020-04-01 & -- \\
J0959$-$4809 & 10 & 2020-11-01 & 2021-03-15 & & J1653$-$4249$^{\ast}$ & 2 & 2021-06-02 & 2021-10-22 & & J1918$+$1444 & 2 & 2020-04-13 & 2020-04-22 \\
J1001$-$5507 & 2 & 2020-10-01 & 2020-10-07 & & J1700$-$3312 & 3 & 2021-08-05 & 2021-10-22 & & J1919$+$0134 & 2 & 2020-10-25 & 2021-05-16 \\
J1012$-$5857 & 2 & 2020-09-24 & 2020-09-30 & & J1701$-$3726$^{\ast}$ & 3 & 2021-06-19 & 2021-06-30 & & J1921$+$2153 & 2 & 2020-04-01 & 2020-04-13 \\
J1013$-$5934 & 3 & 2020-10-07 & 2020-12-08 & & J1703$-$3241 & 2 & 2021-01-18 & 2021-01-25 & & J1929$+$1357 & 3 & 2020-04-30 & 2021-05-16 \\
J1016$-$5345 & 4 & 2020-10-07 & 2021-01-03 & & J1705$-$1906 & 1 & 2020-07-30 & -- & & J1932$+$1059 & 1 & 2020-04-01 & -- \\
J1034$-$3224 & 2 & 2020-06-24 & 2020-07-17 & & J1705$-$4108$^{\ast}$ & 2 & 2021-05-23 & 2021-06-02 & & J1935$+$1616 & 1 & 2020-04-01 & -- \\
J1038$-$5831 & 1 & 2020-07-22 & -- & & J1707$-$4053$^{\ast}$ & 1 & 2020-08-14 & -- & & J1939$+$2134 & 11 & 2020-04-01 & 2020-05-26 \\
J1041$-$1942 & 4 & 2020-06-19 & 2021-01-03 & & J1709$-$1640 & 1 & 2020-10-25 & -- & & J1941$-$2602 & 2 & 2020-11-18 & 2020-11-24 \\
J1048$-$5832 & 1 & 2020-05-23 & -- & & J1709$-$4401$^{\ast}$ & 4 & 2021-06-19 & 2021-08-04 & & J1946$+$1805 & 1 & 2020-04-01 & -- \\
J1056$-$6258 & 1 & 2020-05-23 & -- & & J1709$-$4429 & 1 & 2020-04-09 & -- & & J2006$-$0807 & 8 & 2020-04-22 & 2021-05-23 \\
J1110$-$5637 & 2 & 2020-06-19 & 2020-07-23 & & J1717$-$3425$^{\ast}$ & 3 & 2020-12-22 & 2021-02-03 & & J2046$+$1540 & 3 & 2020-04-30 & 2021-06-30 \\
J1114$-$6100$^{\ast}$ & 2 & 2020-07-23 & 2020-08-30 & & J1717$-$4054$^{\ast}$ & 1 & 2021-05-23 & -- & & J2046$-$0421 & 4 & 2020-04-30 & 2020-07-02 \\
J1116$-$4122 & 1 & 2020-08-14 & -- & & J1721$-$3532$^{\ast}$ & 1 & 2020-07-24 & -- & & J2048$-$1616 & 4 & 2020-04-22 & 2020-12-28 \\
J1133$-$6250 & 12 & 2021-04-05 & 2021-09-30 & & J1722$-$3207 & 1 & 2020-07-24 & -- & & J2053$-$7200 & 25 & 2020-06-09 & 2021-09-04 \\
J1136$+$1551 & 2 & 2020-06-05 & 2020-06-24 & & J1731$-$4744 & 1 & 2021-05-23 & -- & & J2144$-$3933 & 11 & 2021-03-29 & 2021-09-21 \\
J1136$-$5525 & 1 & 2020-05-23 & -- & & J1733$-$2228 & 1 & 2021-07-05 & -- & & J2251$-$3711 & 8 & 2021-03-29 & 2021-09-16 \\
J1141$-$3322 & 1 & 2020-07-17 & -- & & J1738$-$3211 & 2 & 2021-06-01 & 2021-06-02 & & J2324$-$6054 & 3 & 2020-07-22 & 2020-08-30 \\
J1146$-$6030 & 3 & 2020-09-24 & 2020-12-08 & & J1739$-$1313 & 2 & 2020-07-30 & 2020-11-24 & & J2330$-$2005 & 10 & 2020-04-14 & 2021-02-08 \\
J1157$-$6224$^{\ast}$ & 1 & 2020-05-23 & -- & & J1739$-$2903 & 1 & 2020-04-01 & -- & & J2346$-$0609 & 5 & 2020-05-26 & 2021-02-24 \\
J1202$-$5820 & 1 & 2020-08-14 & -- & & J1739$-$3131$^{\ast}$ & 2 & 2021-02-08 & 2021-03-28 & & & & & \\
\noalign{\vskip -1.2ex}
\multicolumn{4}{@{}c@{}}{\dashedrule} & & \multicolumn{4}{@{}c@{}}{\dashedrule} & & \multicolumn{4}{@{}c@{}}{\solidrule} \\%
\end{tabular}
\end{table*}
\end{appendix}

\end{document}